\documentclass[twocolumn]{aastex701}
\journalinfo{Draft version December 16, 2026}
\usepackage{amsmath}
\usepackage{graphicx}

\makeatletter
\@ifclassloaded{aastex631}{%
  \RequirePackage{etoolbox}
  \patchcmd{\endacknowledgments}{\vbox{\unvbox\ackbox}}{\unvbox\ackbox}{}{}
  \let\legacyAuthor\author
  \def\author{\@ifnextchar[{\authorWithID}{\legacyAuthor}}
  \def\authorWithID[orcid=#1]{\legacyAuthor[#1]}
  \let\legacyEmail\email
  \renewcommand{\email}[2][]{\if\relax\detokenize{#1}\relax\else\legacyEmail{#2}\fi}
  \providecommand{\uat}[2]{\href{https://astrothesaurus.org/uat/#2}{#1}}
}{}
\makeatother

\shorttitle{Disks and outflows in the first Roman images}
\shortauthors{Tata et al.}

\newcommand{\um}{\ensuremath{\,\mu\mathrm{m}}}
\newcommand{\kmps}{\ensuremath{\mathrm{km\,s^{-1}}}}
\newcommand{\masyr}{\ensuremath{\mathrm{mas\,yr^{-1}}}}
\newcommand{\Htwo}{\texorpdfstring{H$_2$}{H2}}
\newcommand{\FeII}{[\ion{Fe}{2}]}
\newcommand{\thetaC}{$\theta^1$\,Ori\,C}

\begin{document}

\title{Protoplanetary Disks and Outflows in the First Public Roman Images of Orion and NGC 3324}

\author[orcid=0009-0005-1055-5848]{R. Tata}
\affiliation{Department of Physics and Astronomy, Ohio University, Athens, OH 45701, USA}
\email[show]{tatar@ohio.edu}

\author[orcid=0000-0002-4481-0094]{N. Phan-Bao}
\affiliation{Department of Physics, International University, VNU-HCM, Ho Chi Minh City, Vietnam}
\affiliation{Viet Nam National University Ho Chi Minh City, Vietnam}
\email{pbngoc@hcmiu.edu.vn}

\author[orcid=0000-0002-7084-487X]{H. Bouy}
\affiliation{Laboratoire d'Astrophysique de Bordeaux, Univ. Bordeaux, CNRS, B18N, all\'ee Geoffroy Saint-Hilaire, 33615 Pessac, France}
\email{herve.bouy@u-bordeaux.fr}

\author[orcid=0000-0002-1208-4833]{E. L. Mart\'{\i}n}
\affiliation{Instituto de Astrof\'{\i}sica de Canarias, E-38205 La Laguna, Tenerife, Spain}
\email{ege@iac.es}

\author[orcid=0000-0002-5084-168X]{E. Martioli}
\affiliation{Laborat\'{o}rio Nacional de Astrof\'{\i}sica (LNA/MCTI), Rua dos Estados Unidos 154, 37504-364 Itajub\'{a}, MG, Brazil}
\email{emartioli@lna.br}

\author[orcid=0000-0002-3612-8968]{N. Lodieu}
\affiliation{Instituto de Astrof\'{\i}sica de Canarias, E-38205 La Laguna, Tenerife, Spain}
\email{nlodieu@iac.es}

\begin{abstract}
Near-infrared images at HST and JWST resolution cover star-forming regions a few arcminutes at a time, which limits comparisons of disks and outflows across regions and epochs. We compare the first public images of the Nancy Grace Roman Space Telescope, which covers 0.28\,deg$^2$ at 0.2\arcsec, from commissioning in 2026 October, with HST and JWST images of the Orion Nebula and NGC~3324 at a common resolution. The 2026 Roman images recover the \Htwo\ structure that JWST imaged in 2022, and the four-year baseline reveals changes. In NGC~3324, a nebula at the base of the jet MHO~1635 brightened at 2\um\ by a factor of $8.5\pm2.1$ between 2022 and 2026, mostly in scattered continuum. We favour an accretion outburst of its source, which a K-band spectrum can test. In Orion, the extended \Htwo\ emission of the BN/KL outflow moved outward at $31\pm7$\,\kmps, a quarter of the median speed (130\,\kmps) of seven compact \FeII\ knots with reproducible motions; if the knots were ejected in AD~1475, their kinematic ages imply that they have decelerated, as earlier proper motions suggested. One chain of \Htwo\ knots may belong to both catalogued flows SMZ~27 and 28. The other comparisons confirm published structure: Roman resolves 70 of 219 objects in the HST Orion Nebula Cluster atlas, seven of eight measured silhouette disks match HST in orientation within 2\arcdeg, and four catalogued flows show knot chains or cavities within 12\arcdeg\ of their axes.
\end{abstract}

\keywords{\uat{Protoplanetary disks}{1300}; \uat{Proplyds}{1296}; \uat{Stellar jets}{1607}; \uat{Herbig-Haro objects}{722}; \uat{Proper motions}{1295}; \uat{Protostars}{1302}; \uat{Star forming regions}{1565}; \uat{Eruptive variable stars}{476}; \uat{Infrared astronomy}{786}}

\section{Introduction}\label{sec:intro}

Much of what we know about disks in clusters with massive stars comes from a few fields imaged at high angular resolution. In the Orion Nebula Cluster (ONC), images from the Hubble Space Telescope (HST) revealed disks seen in silhouette against the bright nebula and photoevaporating disks, the proplyds, whose ionization fronts face the O star \thetaC\ \citep{ODell1993,McCaughrean1996,Bally1998,Bally2000}. The images of the HST Treasury Program on the ONC \citep{Robberto2013}, taken with the Wide Field Channel of the Advanced Camera for Surveys (ACS/WFC), gave an atlas of 219 such objects \citep{Ricci2008}, and the cluster has since been observed with ALMA \citep{Mann2014,Eisner2018,Boyden2020}, with the integral-field spectrograph MUSE \citep{Haworth2023,Aru2024} and with the James Webb Space Telescope (JWST) \citep{McCaughrean2023,Habart2024,Berne2024,Luhman2024,Amiot2026}. Models of external photoevaporation predict that the ultraviolet radiation of massive stars truncates disks and shortens their lives \citep{Johnstone1998,Winter2018,ConchaRamirez2019}. Testing them requires disks in many environments \citep{Winter2022}, yet proplyds have been imaged in a handful of other regions \citep{Stecklum1998,Smith2003,Wright2012,MesaDelgado2016,Kim2016,Haworth2021,Booth2026}.

Outflows, which record the accretion history of protostars \citep{Reipurth2001,Bally2016}, have been mapped in the same way. Surveys in the 2.12\um\ line of \Htwo\ at about 1\arcsec\ resolution catalogued the jets of Orion~A \citep{Stanke2002,Davis2009} and of the northern Galactic plane \citep{Froebrich2011}, and optical surveys still find new Herbig--Haro (HH) flows in nearby clouds \citep{Rector2025}. HST and JWST resolved individual jets, their irradiated surfaces and the cavities they open \citep{Reipurth1998,Bally2006,Smith2010,Reiter2013,ODell2015,Habel2021,Reiter2022,Ray2023}. Each of these high-resolution images spans a few arcminutes. Ground-based near-infrared surveys map entire clouds at about 1\arcsec\ \citep{Robberto2010,Meingast2016}, and the early Euclid images of star-forming regions reach 0.16\arcsec\ in one broad optical band \citep{Cuillandre2025,Martin2025}. A comparison of disks and outflows across environments needs near-infrared images at HST resolution over square degrees.

The Nancy Grace Roman Space Telescope provides that combination. Its Wide Field Instrument (WFI) images 0.28\,deg$^2$ at a time with 18 detectors of $4096\times4096$ pixels of 0.11\arcsec\ \citep{Spergel2015,Akeson2019,Mosby2020}. Its planned surveys include a Galactic Plane Survey of 691\,deg$^2$ in four near-infrared filters \citep{Paladini2023,ROTAC2025,RGPS2025}, and time-domain surveys of young clusters have been proposed \citep{Limbach2023,SoaresFurtado2024,Narayan2026}. The first public Roman images come from the commissioning of the observatory in 2026 October and carry a preliminary calibration. Two of their fields, the Orion Nebula and NGC~3324 on the north-western edge of the Carina complex, have been imaged by HST and JWST, so the Roman images can be compared with them object by object.

\begin{figure*}
\centering
\includegraphics[width=180mm]{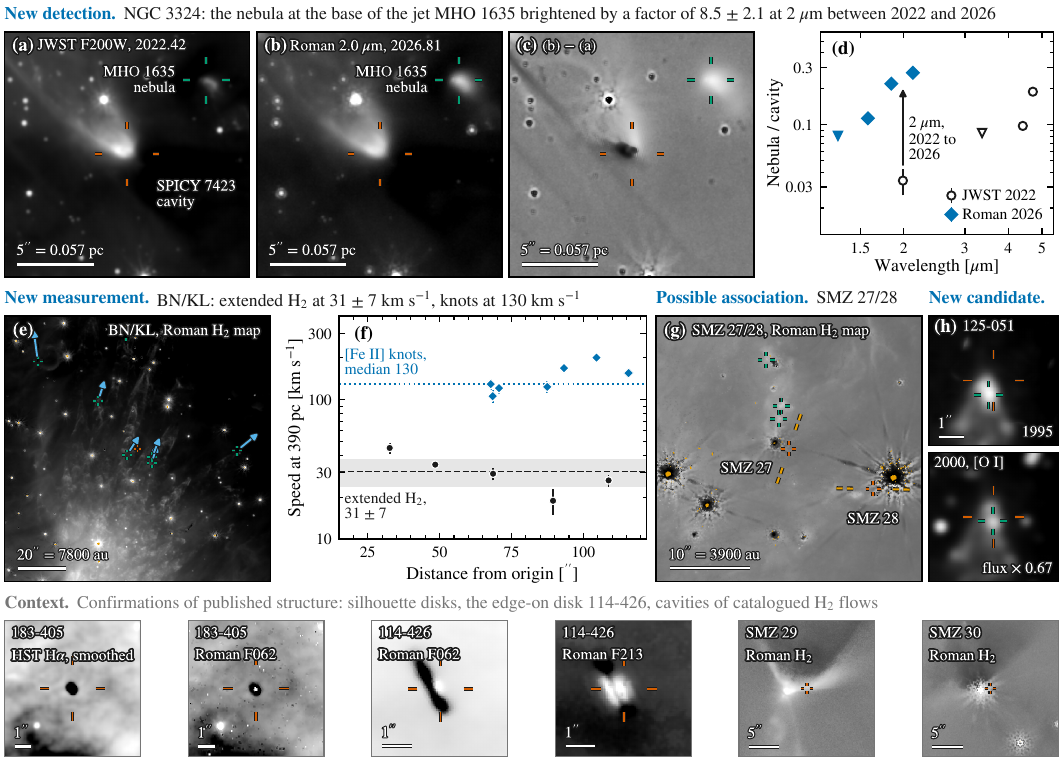}
\caption{New results (upper rows) and confirmations (bottom row). North is up, east left; red crosshairs mark frame centres, green ones the objects of interest. (a) JWST F200W in 2022 at the Roman resolution and (b) Roman at 2.0\um\ in 2026, scaled to the SPICY~7423 cavity, on one stretch; (c) their difference, whose dark spot at the cavity apex (10\% of the local flux) is comparable to the 9\% cavity change (Section~\ref{sec:bright}, Figure~\ref{fig:n3324}e). (d) MHO~1635 nebula-to-cavity flux ratio (triangles, 2$\sigma$ upper limits), 7.3 times higher at 2\um\ in 2026, or $8.5\pm2.1$ with field-star scaling and colour correction. (e) BN/KL in the Roman \Htwo\ map; arrows, 25 times the 4-yr motions of seven \FeII\ knots. (f) Speeds of extended \Htwo\ (circles; band, $31\pm7$\,\kmps) and of these knots (diamonds). (g) A knot chain at SMZ~27/28; dashes, catalogued axes. (h) 125-051 in [\ion{O}{1}]; flux fell to $0.67\pm0.10$. Bottom: disks 183-405 and 114-426, cavities of SMZ~29 and 30. Data for (d) and (f) are available as Data behind the Figure.}
\label{fig:hero}
\end{figure*}

We make that comparison at a common resolution. In the ONC we compare silhouette disks and proplyds with HST images in H$\alpha$, and the explosive outflow from the Becklin--Neugebauer/Kleinmann--Low (BN/KL) region of the Orion Molecular Cloud~1 (OMC-1) and the \Htwo\ flows of Orion~A with JWST and the \Htwo\ surveys; in NGC~3324 we compare the western rim with JWST. Most of these comparisons confirm published structure, and in doing so they show what Roman measures: sizes, orientations and positions agree with those in the HST and JWST images, except where the Roman band changes the contrast of a structure, as for disks whose stars outshine them in F062. Because the JWST images are four years older, the comparison also measures change. A nebula at the base of the jet MHO~1635 in NGC~3324, a molecular hydrogen emission-line object (MHO) of the catalogue of \citet{Davis2010}, brightened eightfold at 2\um, and we favour an accretion outburst of its source as the cause. The extended \Htwo\ emission of the BN/KL outflow moved at a quarter of the speed of its compact knots. Figure~\ref{fig:hero} shows these results, and Table~\ref{tab:summary} sets them beside the confirmations.

\section{Observations and image processing}\label{sec:obs}

\subsection{Roman images}\label{sec:roman}

\begin{figure*}
\centering
\includegraphics[width=180mm]{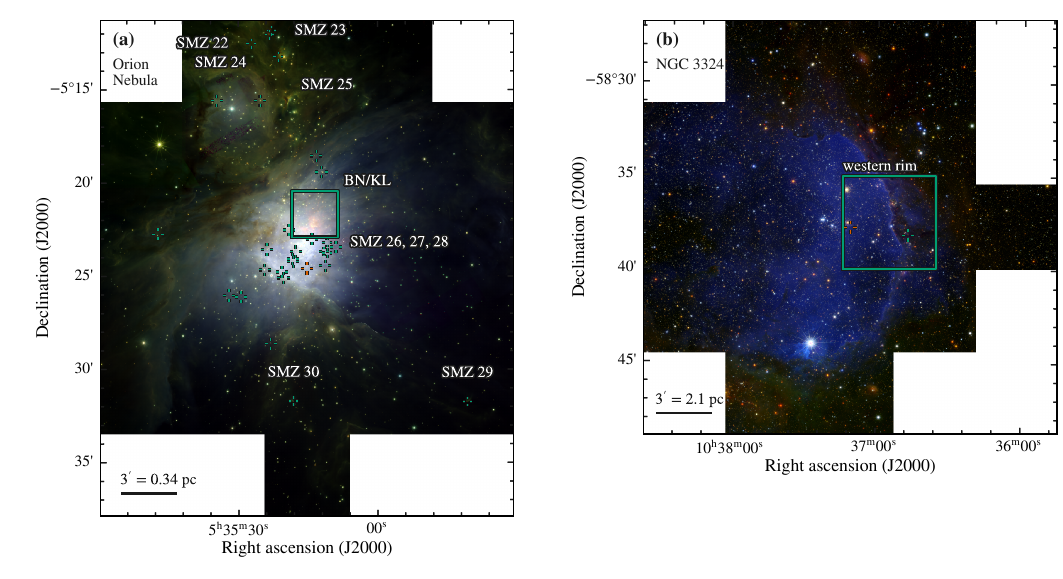}
\caption{The two Roman fields, north up and east left, at 1.1\arcsec\ per pixel. (a) The Orion Nebula in F213 (red), F158 (green) and F106 (blue); (b) NGC~3324 in F213, F129 and F062. Each channel has an asinh stretch, and white areas are outside the mosaics. Red crosshairs: frame centres. Green crosshairs: the disks and proplyds of Figures~\ref{fig:sil} and \ref{fig:proplyds}, the catalogued \Htwo\ flows of \citet{Stanke2002} with their SMZ numbers (Section~\ref{sec:flows}), and the protostar SPICY~7423 (Section~\ref{sec:spicy}). Green boxes: the fields of Figures~\ref{fig:bnkl}(a) and \ref{fig:n3324}(a).}
\label{fig:overview}
\end{figure*}

Roman observed the Orion Nebula on 2026 October 8 in five filters and NGC~3324 on October 23 in eight (Table~\ref{tab:obs}). We used the level-3 visit coadds from the Barbara A. Mikulski Archive for Space Telescopes (MAST): the calibrated image of each visit, filter and sky cell, a tile of 4.6\arcmin, resampled onto a grid of 0.055\arcsec\ pixels by the Roman calibration software \citep[romancal;][]{romancal}. The Orion mosaic spans $22\arcmin\times27\arcmin$ around the Trapezium, mostly with two visits, and the mosaic of NGC~3324 the sky cells within about 10\arcmin\ of the cluster (Figure~\ref{fig:overview}).

\begin{deluxetable}{lccccc}
\tabletypesize{\footnotesize}
\tablecaption{Roman images\label{tab:obs}}
\tablehead{\colhead{Filter} & \colhead{Band} & \multicolumn{2}{c}{Orion} & \multicolumn{2}{c}{NGC 3324} \\
\colhead{} & \colhead{($\mu$m)} & \colhead{$t$ (s)} & \colhead{FWHM ($''$)} & \colhead{$t$ (s)} & \colhead{FWHM ($''$)}}
\startdata
F062 & 0.48--0.76 & 882 & 0.173 & 1499 & 0.175 \\
F087 & 0.76--0.98 & \nodata & \nodata & 1347 & \nodata \\
F106 & 0.93--1.19 & 882 & 0.187 & 1499 & 0.177 \\
F129 & 1.13--1.45 & \nodata & \nodata & 1499 & 0.182 \\
F146 & 0.93--2.00 & 882 & 0.221 & 645 & \nodata \\
F158 & 1.38--1.77 & 882 & 0.204 & 1499 & 0.189 \\
F184 & 1.68--2.00 & \nodata & \nodata & 1157 & 0.195 \\
F213 & 1.95--2.30 & 882 & 0.217 & 1708 & 0.200 \\

\enddata
\tablecomments{Orion: programme 1083, 2026 October 8 (epoch 2026.77); NGC~3324: programme 1059, 2026 October 23 (2026.81). Band: half-power range of the filter. $t$: exposure time of the combined image, for Orion at the median of the objects of this paper in every filter (the range is 294--4118\,s), for NGC~3324 at SPICY~7423. FWHM: median full width at half maximum of isolated field stars in the combined image. The F087 and F146 images of NGC~3324 are not used here.}
\end{deluxetable}

\subsection{Alignment and combination}\label{sec:align}

The visit coadds of Orion are misaligned with one another: against isolated Gaia DR3 stars \citep{Gaia2016,Gaia2023,Lindegren2021} moved to the epoch of the observation, the stars of one coadd are displaced by up to 0.4\arcsec, and the displacement changes across some coadds. We fitted an affine transformation to each coadd from 3470 stars that overlapping coadds share, tied the common frame to 537 Gaia stars with an rms of 17--28\,mas, and resampled every coadd. After matching the background levels of overlapping visits, we combined the coadds with weights proportional to exposure time, rejecting values more than 5$\sigma$ plus 15\% of the local level from the median of the other visits; sixteen coadds with smeared stars fill only pixels that no other coadd covers. Field stars in the combined images have a FWHM of 0.17\arcsec\ in F062 and 0.19--0.22\arcsec\ in the infrared filters (Table~\ref{tab:obs}). The NGC~3324 coadds were combined in the same way but without the fit to each coadd. Their stars have a FWHM of 0.18--0.20\arcsec, and their positions agree between filters within 3\,mas.

\subsection{HST and JWST images}\label{sec:hstjwst}

For the disks we used ACS/WFC images in F658N from the multi-visit mosaics of the Hubble Advanced Products at MAST. They combine the exposures taken from 2002 to 2015, among them those of the Treasury Program \citep{Robberto2013}, and have a resolution of about 0.07\arcsec. In ACS/WFC this filter passes H$\alpha$ and the [\ion{N}{2}]\,$\lambda6583$ line, and we call it the H$\alpha$ band; the narrower WFPC2 filter of the same name passes [\ion{N}{2}] alone (Section~\ref{sec:hst}, Appendix~\ref{app:blind}). For BN/KL we used the NIRCam \citep{Rieke2023} mosaics of JWST \citep{Gardner2023} programme 1256 \citep{McCaughrean2023}, taken at a mean epoch of 2022.75: F212N, which includes the 2.12\um\ line of \Htwo, F162M, which includes the 1.644\um\ line of \FeII, and F182M, which records the continuum and Pa$\alpha$. For NGC~3324 we used the NIRCam images of the Early Release Observations \citep{Pontoppidan2022} in F200W, F335M, F444W and F470N, taken in 2022 June (epoch 2022.42). We reprojected all of them onto the Roman grid by bilinear interpolation. Wherever we compare structure at the Roman resolution, we smoothed them with a Gaussian that brings their FWHM to that of the Roman image. The JWST frame of NGC~3324 is offset from the Roman frame by 53\,mas, which we measured from 90 stars and removed.

\subsection{Line maps}\label{sec:linemaps}

Several Roman filters include lines that trace the structures we study. F062 includes H$\alpha$ and the optical forbidden lines of ionized gas, F158 the \FeII\ line at 1.644\um, F184 Pa$\alpha$, and F213 the 1--0~S(1) line of \Htwo\ at 2.12\um\ and Br$\gamma$. To isolate the \Htwo\ emission in Orion we subtracted the stellar continuum with F158, forming the line map F213\,$-$\,1.10\,F158, where $1.10\pm0.04$ is the median F213/F158 flux ratio of field stars. Because F158 also includes \FeII, the map removes \FeII\ emission along with the continuum: seven of the eleven \FeII\ knots of Section~\ref{sec:knots} are negative in it, and in boxes dominated by \Htwo\ (Section~\ref{sec:pm}) the subtraction lowers the median structure amplitude (Section~\ref{sec:pm}) by 14\%. We use the map to show the \Htwo\ morphology and to select knots in the catalogued flows, and we measure motions in F213 and F158 themselves. In NGC~3324 we used F184, which is closer in wavelength to F213 and has no \FeII\ line, and formed F213\,$-$\,0.92\,F184 with the factor again from field stars. For JWST we formed the map F470N\,$-$\,0.91\,F444W of the \Htwo\ 0--0~S(9) line at 4.69\um, as \citet{Reiter2022} did. These maps also respond to scattered light whose colour differs from that of the stars. Light redder than the stars appears bright and bluer light dark, so outflow cavities seen in reflection appear in the maps along with the line emission.

\section{Disks in the Orion Nebula Cluster}\label{sec:disks}

\subsection{Silhouette disks}\label{sec:sil}

\begin{figure*}
\centering
\includegraphics[width=180mm]{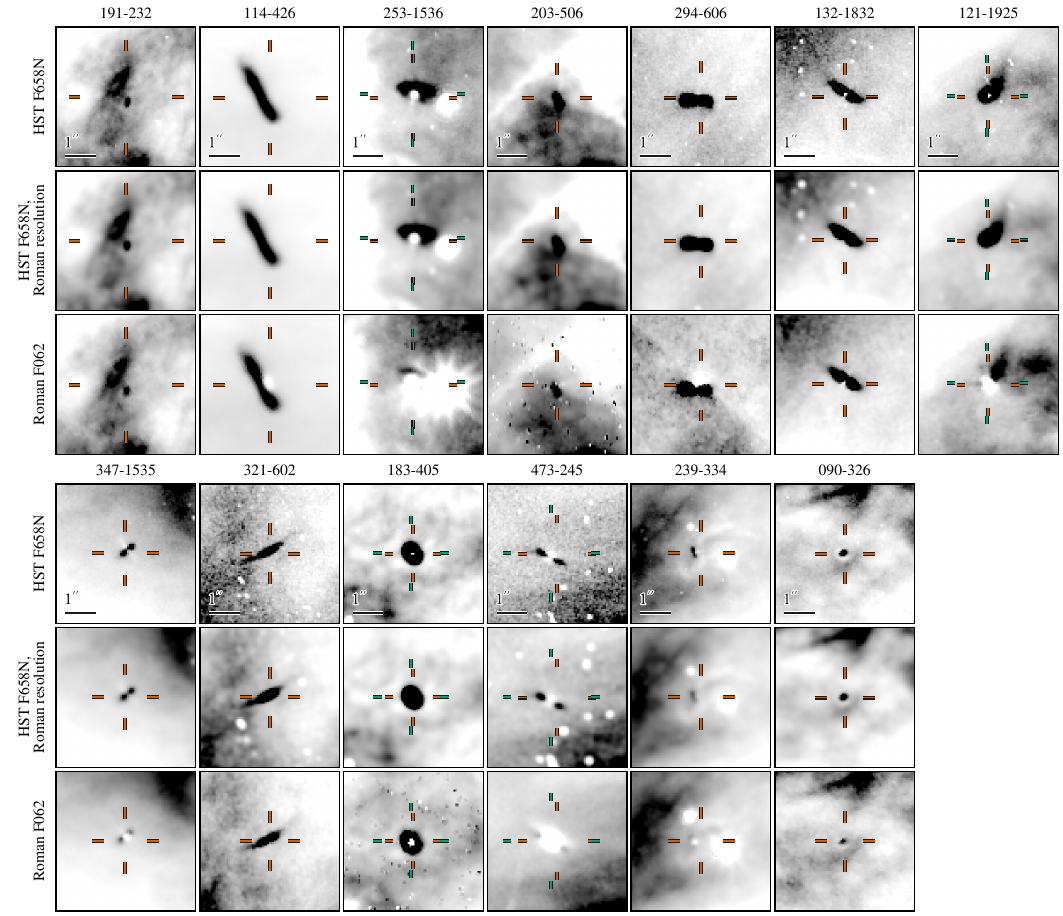}
\caption{The 13 silhouette disks of the HST atlas that Roman resolves, in the order of Table~\ref{tab:disks}. Rows are HST ACS F658N (H$\alpha$), the same image smoothed to the Roman F062 resolution, and Roman F062. All panels are 4.5\arcsec\ wide on the Roman grid of 0.055\arcsec\ pixels, north up and east left, with an asinh stretch from the 2nd percentile of the panel to the 99.5th percentile near its centre or twice the median level, whichever is lower. Red crosshairs: positions of \citet{Ricci2008} at the frame centres, with a gap equal to the enclosing radius of the measurement. Green crosshairs: Gaia DR3 positions of the stars at the Roman epoch. Saturated star cores are white and pixels without data gold.}
\label{fig:sil}
\end{figure*}

Against the bright nebula, F062 shows 13 of the 28 silhouette disks of the HST atlas as dark ellipses (Figure~\ref{fig:sil}; Section~\ref{sec:atlas}). We measured all 13 in the same way in Roman F062, in HST F658N and in HST F658N smoothed to the Roman resolution. In each image we fitted a quadratic surface to the nebula around the disk and converted the image into absorption depth, $D=1-I/B$, where $I$ is the observed and $B$ the fitted background intensity. We then computed $D$-weighted second moments over the connected pixels whose depth exceeds a fraction of the peak. The major axis is the diameter of the uniform ellipse with the same second moment, and its error is half the 16--84\% range of the values from nine combinations of depth threshold and inner radius of the background region. These radii are 1.2--1.6 times an enclosing radius fixed on the full-resolution HST image: the extent of the silhouette core above half its peak depth, plus 0.3\arcsec\ (0.6--1.5\arcsec).

\begin{deluxetable*}{lcccccc}
\tabletypesize{\footnotesize}
\tablewidth{0pt}
\tablecaption{Silhouette disks in Roman F062 and HST F658N\label{tab:disks}}
\tablehead{\colhead{Disk} & \multicolumn{3}{c}{Major axis ($''$)} & \multicolumn{2}{c}{Position angle (\arcdeg)} & \colhead{Major axis} \\
\colhead{} & \colhead{Roman} & \colhead{HST smoothed} & \colhead{HST} & \colhead{Roman} & \colhead{HST smoothed} & \colhead{(au)}}
\startdata
191-232$^{\rm c}$ & $3.67\pm0.66$ & $3.51\pm0.41$ & $3.46$ & $172.5\pm4.2$ & $170.6\pm5.3$ & 1350 \\
114-426 & $2.69\pm0.09$ & $2.55\pm0.08$ & $2.54$ & $27.9\pm0.2$ & $28.2\pm0.2$ & 990 \\
253-1536$^{\rm a}$ & $2.81\pm0.93$ & $2.13\pm0.51$ & $2.07$ & $158.3\pm12.1$ & $83.9\pm26.5$ & 810 \\
203-506 & $1.72\pm0.17$ & $1.74\pm0.18$ & $1.67$ & $73.8\pm7.9$ & $95.5\pm5.6$ & 650 \\
294-606 & $1.03\pm0.05$ & $1.00\pm0.06$ & $0.99$ & $84.5\pm0.5$ & $85.3\pm0.2$ & 390 \\
132-1832 & $1.04\pm0.11$ & $1.04\pm0.11$ & $0.96$ & $58.4\pm0.2$ & $57.8\pm0.7$ & 370 \\
121-1925$^{\rm a}$ & $0.91\pm0.10$ & $0.96\pm0.18$ & $0.85$ & $148.5\pm43.8$ & $135.4\pm5.7$ & 330 \\
347-1535$^{\rm a}$ & $0.34\pm0.03$ & $0.78\pm0.05$ & $0.74$ & $144.4\pm39.3$ & $128.9\pm0.9$ & 290 \\
321-602 & $0.89\pm0.18$ & $0.75\pm0.16$ & $0.70$ & $116.6\pm0.5$ & $117.0\pm0.6$ & 270 \\
183-405 & $0.80\pm0.03$ & $0.71\pm0.03$ & $0.69$ & $38.1\pm0.9$ & $38.1\pm1.5$ & 270 \\
473-245$^{\rm a}$ & \nodata & $0.60\pm0.15$ & $0.50$ & \nodata & $73.7\pm3.1$ & 190 \\
239-334$^{\rm b}$ & \nodata & $0.46\pm0.04$ & $0.46$ & \nodata & $7.0\pm1.6$ & 180 \\
090-326 & $1.39\pm0.12$ & $1.14\pm0.37$ & $0.30$ & $116.8\pm4.7$ & $117.4\pm8.5$ & 120 \\

\enddata
\tablecomments{All silhouette disks of the atlas of \citet{Ricci2008} that Roman resolves (Section~\ref{sec:atlas}), ordered by the major axis in HST. Major axis: diameter of the uniform ellipse with the same second moment of the absorption depth; errors are half the 16--84\% range over nine choices of depth threshold and background radius. HST smoothed: F658N smoothed to the Roman F062 resolution on the Roman grid; HST: the same image at full resolution. Position angles of the major axis, east of north. Last column: the HST major axis at 390\,pc. Notes: (a) the central star, bright in F062, fills part of the silhouette; (b) the silhouette is 5\% deep at the Roman resolution; (c) the disk lies along a dark lane of the nebula, part of which enters the moments in all three images.}
\end{deluxetable*}

In eight disks the silhouette is as deep in F062 as in HST at the Roman resolution, and the two give the same shape (Table~\ref{tab:disks}). The smallest of the eight, 090-326, is 0.30\arcsec\ long in HST, but at the Roman resolution it merges with dark filaments of the nebula, which both smoothed images include in its moments. In 203-506, which lies on the Orion Bar and whose F062 image has many corrupted pixels, the orientations differ by $22\pm10\arcdeg$. The other seven orientations agree within 2\arcdeg, consistent with their errors of 0.3--10\arcdeg, and the Roman major axes of all eight are longer by $0.10\pm0.03\arcsec$ on average (rms 0.09\arcsec), about half the F062 FWHM.

In the other five disks the star decides the result. F062 is nearly 30 times wider than F658N and adds the stellar continuum, so a star that is faint against the nebula in H$\alpha$ can outshine it in F062. In 121-1925, 253-1536 and 473-245 the star is 5--10 times brighter than the nebula at the centre of the silhouette in F062, against 1.0--1.7 times in F658N at the same resolution. Its light fills most of the silhouette (Figure~\ref{fig:sil}), so that the moments of 473-245 cannot be measured and those of 121-1925 and 253-1536 follow the remaining dark patches. In 347-1535 the star divides the silhouette into two dark lobes, of which the moments measure one, and in 239-334 the silhouette is too shallow to measure at the Roman resolution. Roman F062 therefore measures the shapes of silhouette disks of about 270\,au and larger, at the 390\,pc that we adopt for the ONC \citep{Kounkel2017}, provided that the star does not outshine the nebula in F062; a smaller disk such as 090-326 merges with the dark filaments around it.

The edge-on disk 114-426 changes its appearance with wavelength (Figure~\ref{fig:proplyds}, last column). In F062 it is a silhouette against the nebula and in F106 a dark lane with scattered light at its centre, while in F213 two lobes of scattered light flank the midplane and the outer ends of the disk are dark against the nebula. As the nebular background fades toward longer wavelengths and more starlight escapes along the poles, the edge-on disk turns from a silhouette into a bipolar reflection nebula. Near-infrared HST images showed the same change \citep{McCaughrean1998}, and JWST images follow it to 5\um\ \citep{Ballering2025}. The wavelength dependence of the silhouette has been used to measure the sizes of the grains in this disk \citep{Throop2001,Miotello2012}, and the Roman visits record it for all 13 resolved silhouettes at once.

\subsection{Proplyds}\label{sec:proplyds}

\begin{figure*}
\centering
\includegraphics[width=180mm]{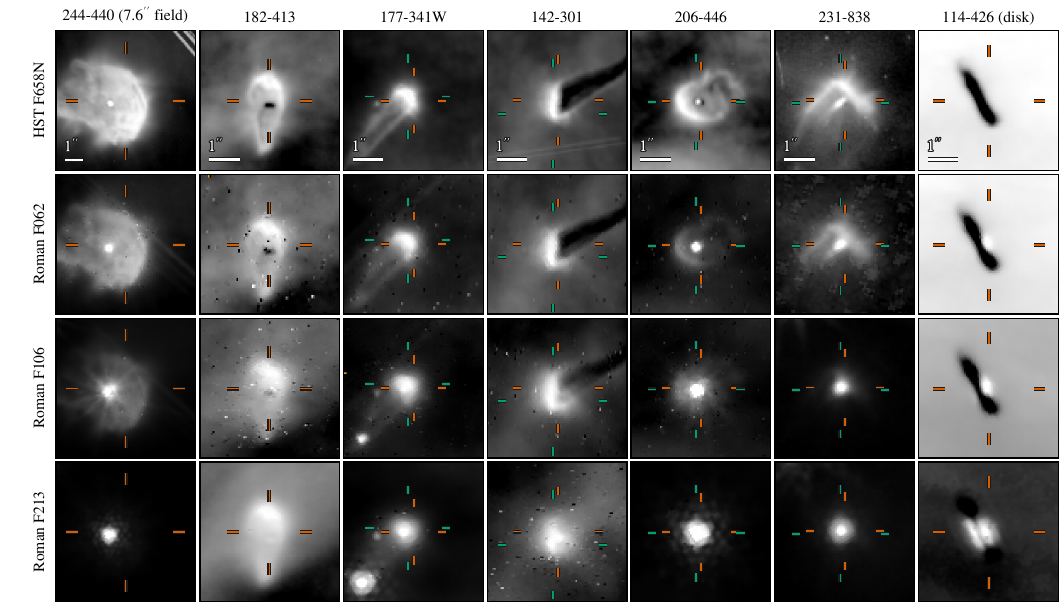}
\caption{Proplyds and, in the last column, the edge-on silhouette disk 114-426 in HST and Roman. Rows are HST ACS F658N and Roman F062, F106 and F213. Panels share the Roman grid, north up and east left, with an asinh stretch from the 2nd percentile of the panel to the 99.5th percentile near its centre; the panels of 244-440 cover a wider field than the others. Red crosshairs: positions of \citet{Ricci2008} at the frame centres. Green crosshairs: Gaia DR3 positions of the stars at the Roman epoch, where Gaia measured them. Saturated star cores are white and pixels without data gold.}
\label{fig:proplyds}
\end{figure*}

F062 also shows the ionization fronts of the larger proplyds (Figure~\ref{fig:proplyds}), from the shell of 244-440, which drives a bright jet \citep{Kirwan2023}, to the dark disk inside the front of 182-413. The fronts emit most of their light in the recombination and forbidden lines that F062 includes, so they fade toward the infrared, and in F213 the central stars dominate.

\subsection{The HST atlas at Roman resolution}\label{sec:atlas}

To find how many of the HST objects Roman resolves, we classified the F062, F106 and F213 images of all 219 objects of the atlas of \citet{Ricci2008} twice, without the HST images. An object counts as resolved when the structure that HST shows (front, tail, silhouette, nebulosity or jet) is recognizable. The two classifications agree on 180 objects, and we classified the other 39 with the smoothed HST image for comparison. Roman resolves 70 objects, among them 13 of the 28 silhouette disks and 51 of the 178 proplyds; two are marginal, and saturated stars, diffraction spikes or detector artefacts spoil 24. The comparison with HST decided 24 of the 70, so from the Roman images alone the count is between 46, the objects that both classifications call resolved, and 85, those that either does. Of ten objects chosen at random among the 46, eight show the same structure in the smoothed HST image, and the other two, 193-1659 and 199-1508, show structure in Roman that HST does not.

\section{Outflows in Orion}\label{sec:outflows}

\subsection{The BN/KL outflow in Roman and JWST}\label{sec:bnkl}

\begin{figure*}
\centering
\includegraphics[width=180mm]{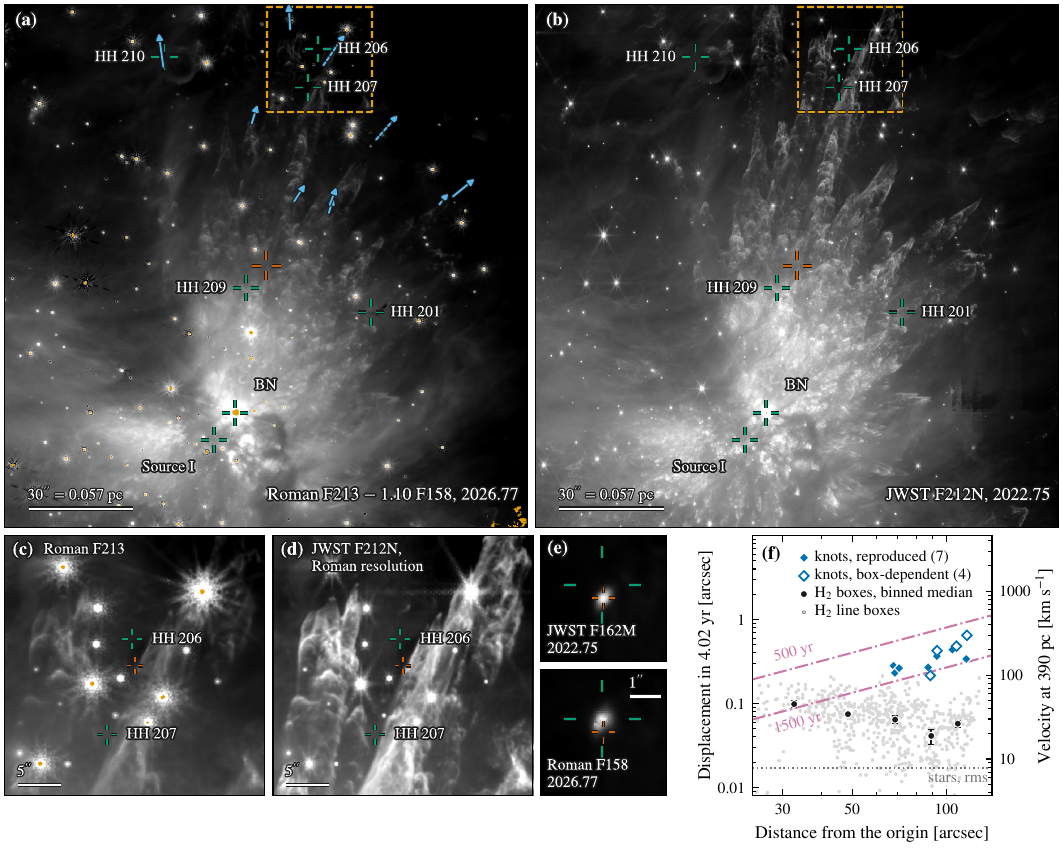}
\caption{The BN/KL outflow in Roman (2026.77) and JWST (2022.75) on the Roman grid, north up and east left, with asinh stretches. (a) Roman line map F213\,$-$\,1.10\,F158 and (b) JWST F212N, binned $3\times3$; gold marks pixels without valid data. Because F158 includes the \FeII\ line, (a) is negative at seven of the eleven knots, which are bright in \FeII\ (Section~\ref{sec:linemaps}). Green crosshairs: Herbig--Haro objects, BN and source~I. Red crosshair: frame centre. Dashed gold box: the field of (c) and (d). Light-blue arrows in (a): displacements of the eleven compact knots of Table~\ref{tab:knots}, magnified 25 times; solid for the seven whose motions the template correlation reproduces (Section~\ref{sec:knots}), dashed for the other four. (c) Roman F213 and (d) JWST F212N smoothed to the Roman resolution, around HH~206 and HH~207. (e) The knot south of HH~210 in JWST F162M smoothed to the Roman resolution and in Roman F158; red crosshair: position in 2022; green crosshair: position in 2026. (f) Radial displacement against distance from the origin of the outflow: \Htwo\ line boxes that moved outward (light gray dots), their medians in distance bins (black circles; Table~\ref{tab:motion}), the total displacements of the compact knots, which move within 19\arcdeg\ of radial (filled blue diamonds for the seven reproduced motions, open for the other four), ballistic motion for ages of 500 and 1500\,yr (dash-dot lines) and the rms displacement of the stars (dotted line). The right axis gives the velocity at 390\,pc. Data for (f) are available as Data behind the Figure.}
\label{fig:bnkl}
\end{figure*}

About 550 years ago the dynamical decay of a multiple system of massive stars in the OMC-1 core ejected the Becklin--Neugebauer object (BN), radio source~I and a third star, and launched an explosive outflow \citep{Gomez2005,Zapata2009,Bally2011,Rodriguez2017,Luhman2017,Bally2020}. Its \Htwo\ fingers reach as far as 140\arcsec\ from the core, with bow shocks bright in \FeII\ at their tips \citep{Taylor1984,Allen1993,Bally2015fingers,Youngblood2016}, and ALMA showed more than a hundred CO streamers from the same explosion \citep{Bally2017}. At a common resolution the Roman line map and JWST F212N match feature by feature, in the fingers, the bow-shaped tips and the wakes behind them (Figure~\ref{fig:bnkl}a--d). Over the 4265 boxes in which we compared F213 with F212N (Section~\ref{sec:pm}), the median peak of the normalized cross-correlation is 0.76, against 0.29 when each box is compared with unrelated structure 28\arcsec\ away.

\subsection{Measuring the motion}\label{sec:pm}

The JWST images have a mean epoch of 2022.75 and the Roman images 2026.77, 4.02\,yr later. We smoothed the JWST images to the Roman resolution and paired images that share a line: F212N with F213 for \Htwo, and F162M with F158 for \FeII. A linear, six-parameter transformation fitted to 102 compact stars common to both images ties the two frames, and because these stars are cluster members, the displacements are relative to the cluster. The stars scatter by about 15\,mas about the fit, whose error is below 5\,mas everywhere in the field, and a tie to Gaia DR3 stars alone agrees with it within 7\,mas.

To measure the displacement of the extended emission, we high-pass filtered both images, masked the stars, and computed the normalized cross-correlation in boxes of 3.52\arcsec\ that overlap by half, refining its peak with a parabola. We kept the 760 boxes beyond 15\arcsec\ from the origin whose correlation peak exceeds 0.6 and lies at least 0.1 above any secondary peak, resolved each displacement into radial and tangential components about the origin of the CO streamers \citep{Zapata2009}, and estimated errors by bootstrap resampling of independent blocks of 7\arcsec. Line emission is far stronger in the narrow F212N band than in F213, so the ratio of the structure amplitudes in the two images tells what a box contains; the structure amplitude is the standard deviation of the high-pass-filtered image in the box, and we divide the ratio by the median JWST-to-Roman flux ratio of the stars. This normalized ratio exceeds 3.5 in 607 boxes dominated by the line and is below 1.5 in 52 boxes of scattered continuum; the other 101 boxes hold both (Table~\ref{tab:motion}). Pairing a narrow with a broad band displaces the line boxes by $0.6\pm0.8$\,mas. We measured this at one epoch, with F212N against a synthetic broad band, the sum of F212N and 64 times F182M, whose weight reproduces the median normalized ratio of the line boxes between F212N and F213.

\subsection{Motion of the \Htwo\ emission}\label{sec:h2motion}

Earlier proper motions in the outflow came from individual features: \FeII\ bullets that moved at about 170\,\kmps\ over four years, with the \Htwo\ wakes directly behind them moving with them \citep{Lee2000}, the optical Herbig--Haro objects at the tips of the fingers \citep{Doi2002,ODell2003}, and fingertips at about 300\,\kmps\ in adaptive-optics images \citep{Bally2015fingers}. The JWST and Roman images give the motion of the extended \Htwo\ emission over the whole outflow. It moved away from the origin of the explosion (Table~\ref{tab:motion}): the median radial displacement of the line boxes is $66.5\pm3.3$\,mas, 99\% of them moved outward, and the tangential component is a tenth of the radial one. Single boxes are far less certain than these medians, because extended emission changes its shape between the images: of 12 bright, isolated line boxes measured with three box sizes and local frames, as for the knots (Section~\ref{sec:knots}), two gave motions independent of the box size, 25 and 30\,\masyr, which differ by 7 and 26\,\masyr\ from their values in the 3.52\arcsec\ boxes. The scattered continuum moved by $16\pm2$\,mas radially and $14\pm5$\,mas tangentially, more than the 7\,mas of the stars around it. We attribute this motion to the different point-spread functions of the two telescopes or to changes in the illumination, and we adopt 15\,mas as the systematic floor. With it, the \Htwo\ emission moved at $31\pm7$\,\kmps\ at 390\,pc.

\begin{deluxetable*}{lrccc}
\tabletypesize{\footnotesize}
\tablecaption{Displacements in the BN/KL field, 2022.75 to 2026.77\label{tab:motion}}
\tablehead{\colhead{Sample} & \colhead{$N$} & \colhead{Radial} & \colhead{Tangential} & \colhead{$v_{\rm rad}$} \\
\colhead{} & \colhead{} & \colhead{(mas)} & \colhead{(mas)} & \colhead{(\kmps)}}
\startdata
H$_2$ emission, all distances & 607 & $66.5\pm3.3$ & $6.7\pm3.3$ & 30.6 \\
\quad 15--40$''$ from the origin & 74 & $98.2\pm8.8$ & \nodata & 45.1 \\
\quad 40--60$''$ from the origin & 177 & $74.5\pm3.8$ & \nodata & 34.3 \\
\quad 60--80$''$ from the origin & 167 & $64.1\pm6.7$ & \nodata & 29.5 \\
\quad 80--100$''$ from the origin & 93 & $41.0\pm8.4$ & \nodata & 18.9 \\
\quad 100--140$''$ from the origin & 96 & $57.4\pm5.9$ & \nodata & 26.4 \\
Mixed line and continuum & 101 & $45.7\pm5.5$ & $8.9\pm5.8$ & 21.0 \\
Scattered continuum & 52 & $16.0\pm2.4$ & $14.5\pm5.3$ & 7.4 \\
Stars of the frame tie & 102 & $2.1\pm2.1$ & \nodata & 1.0 \\
\hline
H$_2$, boxes of 1.76$''$ & 2003 & $65.0\pm1.9$ & $11.3\pm2.1$ & 29.9 \\
H$_2$, Roman F213 $-$ 1.10 F158 & 767 & $61.9\pm3.6$ & $10.3\pm3.1$ & 28.5 \\
Same epoch, F212N vs.\ F212N + 64 F182M & 605 & $0.6\pm0.8$ & $-1.1\pm0.8$ & 0.3 \\

\enddata
\tablecomments{Median displacements of boxes of 3.52\arcsec\ (or of stars) between JWST and Roman, radial and tangential about the origin of the CO streamers at 05$^{\rm h}$35$^{\rm m}$14\fs37, $-05\arcdeg22\arcmin27\farcs9$ \citep{Zapata2009}. Boxes are \Htwo\ line boxes, mixed, or scattered continuum by the ratio of their structure amplitudes in F212N and F213 (Section~\ref{sec:pm}). Errors come from bootstrap resampling of blocks of 7\arcsec, and for the stars from their scatter; the scattered continuum sets a systematic floor of 15\,mas. $v_{\rm rad}$: radial displacement as a velocity at 390\,pc. Below the line: the \Htwo\ measurement with boxes of 1.76\arcsec, with the Roman line map in place of F213, and at one epoch (2022), with F212N against the sum of F212N and 64 times F182M, for 605 of the 607 line boxes.}
\end{deluxetable*}

The displacement is larger near the origin (Figure~\ref{fig:bnkl}f): about 100\,mas within 40\arcsec, against 40--65\,mas beyond 60\arcsec. Ejecta moving at constant speed since the encounter would instead have moved in proportion to their distance, by 0.2\arcsec\ at 30\arcsec\ and 0.7\arcsec\ at 100\arcsec. Most of the \Htwo\ emission therefore moves at a small fraction of the speed of the clumps that drive the fingers, unlike the CO streamers, whose radial velocities grow linearly with distance out to 50\arcsec\ \citep{Bally2017}. We interpret the \Htwo\ emission as the wakes of the clumps \citep{Allen1993,Bally2015fingers}: gas shocked as a clump passes and left behind it, so that a finger lengthens while most of its emission moves slowly.

\subsection{Proper motions of the knots}\label{sec:knots}

The fastest gas appears as compact knots at the tips of the fingers. In the \FeII\ pair of images we selected peaks present in both images, displaced by 0.15--0.9\arcsec\ and with no other peak within 1.2\arcsec, and found ten that are the same knot in both images; we also measured the knot south of HH~210, which has a faint neighbour within that distance. To test whether the broader F158 band moves the knots, we centroided them at the JWST epoch in F162M and in a synthetic broad band, F162M plus 0.93 times F140M, whose weight matches the structure ratio of F162M to F158; the centroids differ by at most 11\,mas, a twentieth of the smallest displacement. The 0.15\arcsec\ limit corresponds to 69\,\kmps\ at 390\,pc, so slower compact knots are not in the sample. The eleven knots lie 68--116\arcsec\ from the origin and moved by 0.22--0.65\arcsec\ along directions within 19\arcdeg\ of radial (Table~\ref{tab:knots}).

Template correlation gives a second motion for each knot, with a local frame in place of the global transformation. After smoothing F162M to the F158 resolution and subtracting a smooth background, we cross-correlated each knot in boxes of 0.50, 0.72 and 0.94\arcsec\ and referred its displacement to the 12 nearest stars of the frame tie. Seven knots have correlations above 0.70 in all three boxes and motions that change by less than 5\,\masyr\ between the boxes (last column of Table~\ref{tab:knots}). For these seven the median length of the vector difference between the two motions is 6.6\,\masyr, or 27\,mas in displacement, close to the 25\,mas error of the peak displacements. The speeds of the seven are 106--201\,\kmps, with an error of 12\,\kmps\ per knot, and their median speed, 130\,\kmps, is four times that of the extended \Htwo\ emission. In knots 5, 7, 9 and 11 the motion changes with the box by more than 5\,\masyr, so Table~\ref{tab:knots} lists their peak motions, but we exclude them from the speeds and ages derived here. F212N and F213 form a second, independent pair of images. In it knots 3 and 8 move with the same vector as in \FeII\ within the errors, and knot~8, south of HH~210, moved by 0.44\arcsec\ in both lines (Figure~\ref{fig:bnkl}e), as \citet{Lee2000} found for the wakes behind the bullets. At knots 6 and 10 the \Htwo\ pattern moves about a quarter more slowly than the \FeII\ knot, which suggests that there the two lines come from different parts of the bow shock.

\begin{deluxetable*}{rccrrrrrrrr}
\tabletypesize{\footnotesize}
\tablewidth{0pt}
\tablecaption{Compact knots of the BN/KL outflow\label{tab:knots}}
\tablehead{\colhead{No.} & \colhead{RA (2022)} & \colhead{Dec (2022)} & \colhead{$r$} & \colhead{Displacement} & \colhead{PA$_{\rm motion}$} & \colhead{PA$_{\rm position}$} & \colhead{$\mu$} & \colhead{$v$} & \colhead{$r/\mu$} & \colhead{$\mu_{\rm check}$} \\
\colhead{} & \colhead{(J2000)} & \colhead{(J2000)} & \colhead{($''$)} & \colhead{(mas)} & \colhead{(\arcdeg)} & \colhead{(\arcdeg)} & \colhead{(\masyr)} & \colhead{(\kmps)} & \colhead{(yr)} & \colhead{(\masyr)}}
\startdata
1 & 05 35 13.02 & $-$05 21 23.2 & 68 & 282 & 327 & 343 & 70 & 130 & 970 & 75 \\
2 & 05 35 12.33 & $-$05 21 26.6 & 68 & 231 & 343 & 334 & 57 & 106 & 1190 & 61 \\
3 & 05 35 12.32 & $-$05 21 24.2 & 71 & 264 & 339 & 334 & 66 & 121 & 1080 & 71$^{\rm b}$ \\
4 & 05 35 13.81 & $-$05 21 00.9 & 87 & 269 & 343 & 355 & 67 & 124 & 1310 & 60 \\
5 & 05 35 10.24 & $-$05 21 24.0 & 89 & 215 & 322 & 316 & 54 & 99 & 1660 & \nodata \\
6 & 05 35 09.99 & $-$05 21 21.5 & 93 & 367 & 309 & 315 & 91 & 169 & 1020 & 88 \\
7 & 05 35 11.45 & $-$05 21 05.4 & 93 & 425 & 319 & 332 & 106 & 196 & 880 & \nodata \\
8 & 05 35 15.48 & $-$05 20 44.7 & 105 & 437 & 8 & 9 & 109 & 201 & 960 & 103$^{\rm b}$ \\
9 & 05 35 12.45 & $-$05 20 44.1 & 108 & 482 & 326 & 345 & 120 & 221 & 900 & \nodata \\
10 & 05 35 13.04 & $-$05 20 33.9 & 116 & 338 & 3 & 350 & 84 & 156 & 1370 & 84 \\
11 & 05 35 12.23 & $-$05 20 36.1 & 116 & 649 & 353 & 344 & 161 & 298 & 720 & \nodata \\

\enddata
\tablecomments{Knots measured between JWST F162M (2022.75) and Roman F158 (2026.77): peaks present in both images, displaced by 0.15--0.9\arcsec, without another peak within 1.2\arcsec\ (except knot 8), at least 0.2\arcsec\ wide in Roman, with a JWST-to-Roman peak ratio of 0.8--3.2 (that of the stars is 1.6), and confirmed by inspection. Positions at the JWST epoch; $r$: distance from the origin of the CO streamers \citep{Zapata2009}; PA$_{\rm motion}$ and PA$_{\rm position}$: position angles, east of north, of the displacement and of the knot about that origin; $\mu$: proper motion; $v$: velocity at 390\,pc; $r/\mu$: kinematic age. Errors are 25\,mas in displacement and 12\,\kmps\ in $v$. Knot 8 is the knot south of HH~210 (Figure~\ref{fig:bnkl}e), which moved by 0.437\arcsec\ in \FeII\ and 0.442\arcsec\ in \Htwo. $\mu_{\rm check}$: proper motion from template correlation in three box sizes with a local frame (Section~\ref{sec:knots}), given where the three boxes agree within 5\,\masyr; errors 2--4\,\masyr. (b) The vector in JWST F212N and Roman F213 agrees with that in \FeII\ at the 95\% level.}
\end{deluxetable*}

The kinematic ages $r/\mu$ of the seven knots, where $r$ is the distance from the origin and $\mu$ the proper motion, are 960--1370\,yr. They depend little on the adopted origin: an origin displaced by 10\arcsec\ changes them by at most 15\%, and among all origins within 100\arcsec\ that keep every motion within 25\arcdeg\ of radial, the oldest of the seven knots is always older than 850\,yr. For a radial motion $r/\mu$ is independent of the inclination, and a knot that left the origin when BN and source~I were closest, in AD~$1475\pm6$ \citep{Rodriguez2017}, and kept its speed would have $r/\mu\approx550$\,yr. If the knots were ejected then, they have slowed to 0.40--0.57 of their mean speed since the ejection, as \citet{Lee2000} inferred from the first infrared proper motions of the \FeII\ bullets. We favour this reading, because the knots are the \FeII\ bow shocks at the tips of fingers that the explosion of AD~1475 launched (Section~\ref{sec:bnkl}).

\subsection{Optical Herbig--Haro motions in HST images}\label{sec:hst}

HST has imaged the Orion Nebula with the Wide Field and Planetary Camera~2 \citep[WFPC2;][]{Trauger1994} since 1994. At the positions of the knots of Table~\ref{tab:knots}, projected back with their motions, its optical images in [\ion{O}{1}], [\ion{S}{2}], H$\alpha$ and [\ion{N}{2}] show structures other than those of the 1.64\um\ \FeII\ line, and the few candidate counterparts have competing correlation peaks. A measured change of speed would in any case be small: for a constant deceleration since AD~1475, the ages of the seven knots imply speed changes of 7--15\% over the 27 years between the midpoints of the HST and the JWST--Roman baselines, below the 16--29\% errors of the HST motions measured next.

\begin{figure*}
\centering
\includegraphics[width=180mm]{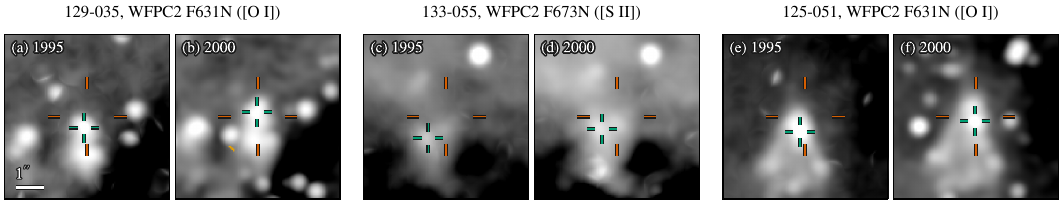}
\caption{The three optical Herbig--Haro features of Table~\ref{tab:hh} with the most significant motions, in HST WFPC2 images of 1995 and 2000. Panels are 6\arcsec\ wide on a common grid of 0.05\arcsec\ pixels smoothed to 0.40\arcsec\ FWHM, north up and east left, each with its own asinh stretch, so brightness should not be compared between panels. Red crosshairs: frame centres, at the positions of \citet{Doi2002}. Green crosshairs: the measured position of the feature in each year. Gold: pixels without data.}
\label{fig:hh}
\end{figure*}

For the optical flow itself, we measured the motions of the BN/KL features that \citet{Doi2002} catalogued, named by their coordinates as in \citet{ODell1994}. For each feature, filter and year we combined at least two exposures, aligned them on cluster stars whose positions we moved to the HST epoch with their proper motions from the JWST and Roman images and their parallaxes, resampled them onto a common north-up grid of 0.05\arcsec\ pixels and smoothed them to 0.40\arcsec\ FWHM. We then cross-correlated the two epochs in boxes of 1.25, 2.05 and 2.85\arcsec\ after removing a smooth background. A motion counts as measured when the correlation exceeds 0.70 in every box, its peak is higher than any secondary peak by at least 0.025, and the three boxes, the two halves of the exposures and smoothings to 0.5 and 0.6\arcsec\ give displacements within 100\,mas of one another. Its error combines these differences with the errors of the frame ties and a floor of 15\,mas. Of 56 comparisons between epochs, 12 pass; the longest, 9.4\,yr for 120-033, gives a motion consistent with zero. Six of the twelve, for five features and all from WFPC2 images taken in 1995 and 2000, are nonzero with $\chi^2>9$ for the two components (Table~\ref{tab:hh}, Figure~\ref{fig:hh}).

\begin{deluxetable*}{lccrrrr}
\tabletypesize{\footnotesize}
\tablecaption{Optical Herbig--Haro features with measured motions\label{tab:hh}}
\tablehead{\colhead{Feature} & \colhead{Filter} & \colhead{Epochs} & \colhead{$\mu_{\rm E}$} & \colhead{$\mu_{\rm N}$} & \colhead{$v$} & \colhead{$v_{\rm D02}$} \\
\colhead{} & \colhead{} & \colhead{} & \colhead{(\masyr)} & \colhead{(\masyr)} & \colhead{(\kmps)} & \colhead{(\kmps)}}
\startdata
125-051 & F631N ([\ion{O}{1}]) & 1995--2000 & $-34\pm14$ & $+77\pm15$ & $156\pm28$ & 142 \\
129-035 & F631N ([\ion{O}{1}]) & 1995--2000 & $-17\pm17$ & $+112\pm18$ & $210\pm34$ & 184 \\
129-035 & F673N ([\ion{S}{2}]) & 1995--2000 & $-17\pm17$ & $+89\pm22$ & $168\pm40$ & 184 \\
130-035 & F631N ([\ion{O}{1}]) & 1995--2000 & $+4\pm23$ & $+68\pm17$ & $127\pm31$ & 123 \\
133-053 & F673N ([\ion{S}{2}]) & 1995--2000 & $-18\pm15$ & $+51\pm16$ & $100\pm29$ & 83 \\
133-055 & F673N ([\ion{S}{2}]) & 1995--2000 & $-21\pm13$ & $+72\pm13$ & $139\pm23$ & 135 \\

\enddata
\tablecomments{Motions measured between HST WFPC2 images of the same filter, relative to the mean motion of the cluster stars in Gaia DR3. Features are named by their coordinates \citep{ODell1994} and listed by \citet{Doi2002}. $v$: speed at 390\,pc. $v_{\rm D02}$: speed of \citet{Doi2002} in [\ion{S}{2}], scaled from 460 to 390\,pc; they quote an accuracy of about 10\,\kmps\ at 460\,pc. Their 1995 and 2000 images are among those we used.}
\end{deluxetable*}

The five features move north at 100--210\,\kmps\ and position angles of 336\arcdeg--3\arcdeg\ (Table~\ref{tab:hh}), speeds and directions similar to those of the infrared knots. The two studies share the 1995 and 2000 images, so a comparison with \citet{Doi2002} tests our alignment and measurement: the three [\ion{S}{2}] speeds, which can be compared line for line, match theirs within our errors. A search of archival image pairs for changes, made without reference to catalogued motions and extended to ACS images of 2004 and 2015, recovers 133-053 and six other features of \citet{Doi2002} at their published speeds (Appendix~\ref{app:blind}).

One feature, the [\ion{O}{1}] emission of 125-051, part of HH~207 in the list of \citet{Doi2002}, is a candidate fading shock: without continuum subtraction, its flux fell to $0.67\pm0.10$ of the 1995 value by 2000, a change of 3.3$\sigma$ that is the only one above 3$\sigma$ among 15 same-filter comparisons and that stays significant ($p=0.013$) after allowing for them.

\subsection{Catalogued \Htwo\ flows}\label{sec:flows}

Nine of the \Htwo\ flows that \citet{Stanke2002} found in narrow-band images of Orion~A are on the Roman mosaic, and we name them by their numbers in that survey with the prefix SMZ, as \citet{Davis2009} do. Four of them, SMZ~22--25, are in OMC-2, where \Htwo\ and CO flows have been mapped \citep{Yu1997,Takahashi2008}. In the Roman line map a flow appears either as a chain of compact knots much brighter in F213 than in F158, or as an outflow cavity in scattered light \citep{Habel2021}, which the map shows because its colour differs from that of the stars.

\begin{figure*}
\centering
\includegraphics[width=180mm]{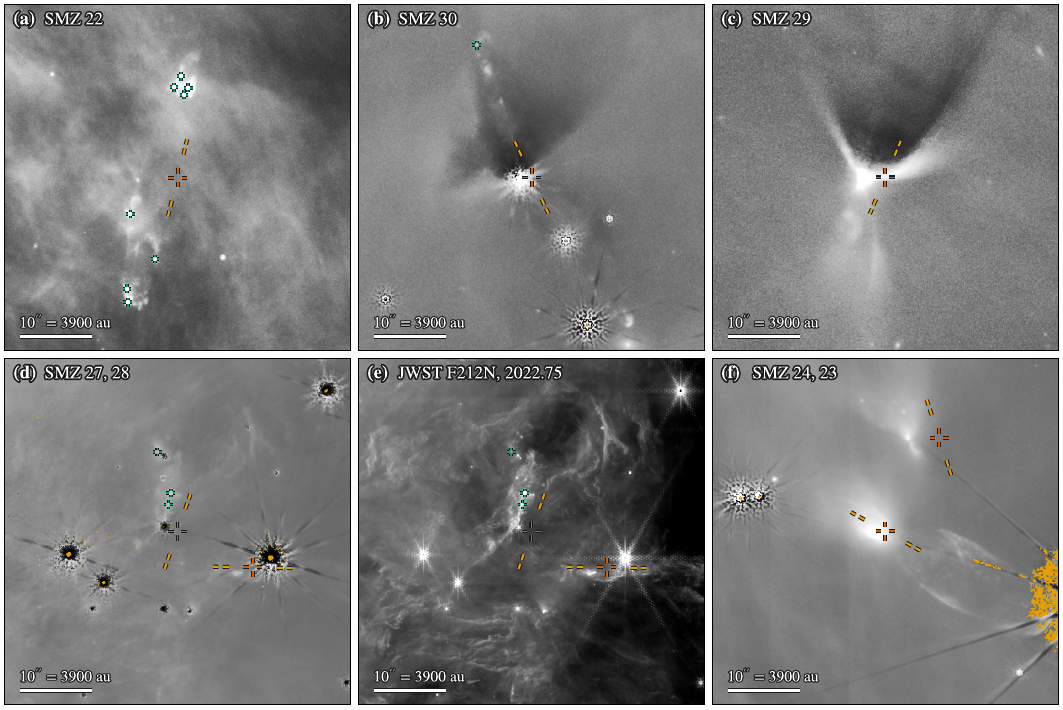}
\caption{Catalogued \Htwo\ flows of \citet{Stanke2002} in the Roman line map F213\,$-$\,1.10\,F158 (2026.77; panels a--d and f) and in JWST F212N (2022.75; panel e, the field of d). Panel titles name the flows. Panels are 48\arcsec\ wide, north up and east left. The line maps have an asinh stretch symmetric about the median, so that line emission and scattered light redder than the stars are bright and bluer scattered light is dark; (e) has an asinh stretch. Red crosshairs: catalogued positions, with the frame centre at the first flow named. Green crosshairs: every knot that defines a measured axis (Table~\ref{tab:flows}), that is, the eight knots of the SMZ~22 chain, the three of the chain shared by SMZ~27 and 28, and the jet knot of SMZ~30, all brighter than 25$\sigma$ in the line map and with an F213/F158 ratio more than four times that of the stars. Gold dashes: catalogued position angles.}
\label{fig:flows}
\end{figure*}

At four flows the Roman structure lies within 12\arcdeg\ of the catalogued axis (Table~\ref{tab:flows}, Figure~\ref{fig:flows}): the chain of eight knots at SMZ~22, the fan-shaped cavity of SMZ~23, the bipolar cavity of SMZ~29, and the cavity and jet knot of SMZ~30. The fan at SMZ~24 opens parallel to that of SMZ~23, 41--56\arcdeg\ from the catalogued axis of SMZ~24; SMZ~25 is centred on a saturated star, and SMZ~26 has no compact knot within 20\arcsec. The knot selection rejects any knot bright in F158, \FeII\ knots included (Section~\ref{sec:linemaps}), so the chains hold only \Htwo\ knots and may miss others. At SMZ~27 and 28, 12\arcsec\ apart in the catalogue, it finds one chain of three knots, which coincides with \Htwo\ filaments in JWST F212N (Figure~\ref{fig:flows}d, e) and lies 33\arcdeg\ from the axis of SMZ~27 and 75\arcdeg\ from that of SMZ~28. We tentatively identify it as one flow associated with both catalogue entries.

\begin{deluxetable*}{lccccccc}
\tabletypesize{\footnotesize}
\tablewidth{0pt}
\tablecaption{Catalogued \Htwo\ flows on the Roman mosaic\label{tab:flows}}
\tablehead{\colhead{SMZ} & \colhead{RA} & \colhead{Dec} & \colhead{PA$_{\rm cat}$} & \colhead{Length$_{\rm cat}$} & \colhead{Roman line map} & \colhead{PA$_{\rm Roman}$} & \colhead{$|\Delta{\rm PA}|$} \\
\colhead{} & \colhead{(J2000)} & \colhead{(J2000)} & \colhead{(\arcdeg)} & \colhead{($''$)} & \colhead{} & \colhead{(\arcdeg)} & \colhead{(\arcdeg)}}
\startdata
22 & 05 35 27.2 & $-$05 12 32 & 166 & 37 & chain of 8 knots over 33$''$ & 166 & 0 \\
23 & 05 35 22.8 & $-$05 11 50 & 18 & 216 & fan-shaped cavity & 18 & 0 \\
24 & 05 35 23.3 & $-$05 12 03 & 61 & 91 & fan-shaped cavity, parallel to SMZ 23 & 5--20 & 41--56 \\
25 & 05 35 21.4 & $-$05 13 14 & 160 & 200 & on a saturated star & \nodata & \nodata \\
26 & 05 35 10.9 & $-$05 23 12 & 125 & 155 & no compact knot within 20$''$ & \nodata & \nodata \\
27 & 05 35 11.6 & $-$05 23 41 & 161 & 13 & chain of 3 knots over 8$''$, \Htwo\ in JWST & 14 & 33 \\
28 & 05 35 10.9 & $-$05 23 46 & 89 & 23 & the chain of SMZ 27 & 14 & 75 \\
29 & 05 34 40.7 & $-$05 31 44 & 157 & 300 & bipolar cavity & 166--169 & 9--12 \\
30 & 05 35 18.2 & $-$05 31 42 & 25 & 54 & cavity and jet knot at 20$''$ & 22 & 3 \\

\enddata
\tablecomments{SMZ: flow number of \citet{Stanke2002}, as used by \citet{Davis2009}; position, position angle and length from \citet{Stanke2002}. Roman line map: appearance in F213\,$-$\,1.10\,F158. PA$_{\rm Roman}$: axis of the knot chain or of the cavity, east of north; $|\Delta{\rm PA}|$: its difference from PA$_{\rm cat}$.}
\end{deluxetable*}

\section{NGC 3324}\label{sec:n3324}

NGC~3324 is on the north-western edge of the Carina complex at 2.35\,kpc \citep{Goppl2022}, where the Roman resolution corresponds to 450\,au: too coarse for disks, but fine enough for the fronts of the \ion{H}{2} region and for outflow cavities. Its western rim, the subject of one of the first JWST images \citep{Pontoppidan2022}, contains young stellar objects found with Spitzer, WISE and Herschel \citep{Ohlendorf2013,Kuhn2021} and 24 \Htwo\ outflows that JWST revealed \citep{Reiter2022}. Our new result in this field is the brightening of a nebula at the base of one of these outflows, the jet MHO~1635 (Sections~\ref{sec:bright} and \ref{sec:what}).

\subsection{The western rim}\label{sec:rim}

\begin{figure*}
\centering
\includegraphics[width=180mm]{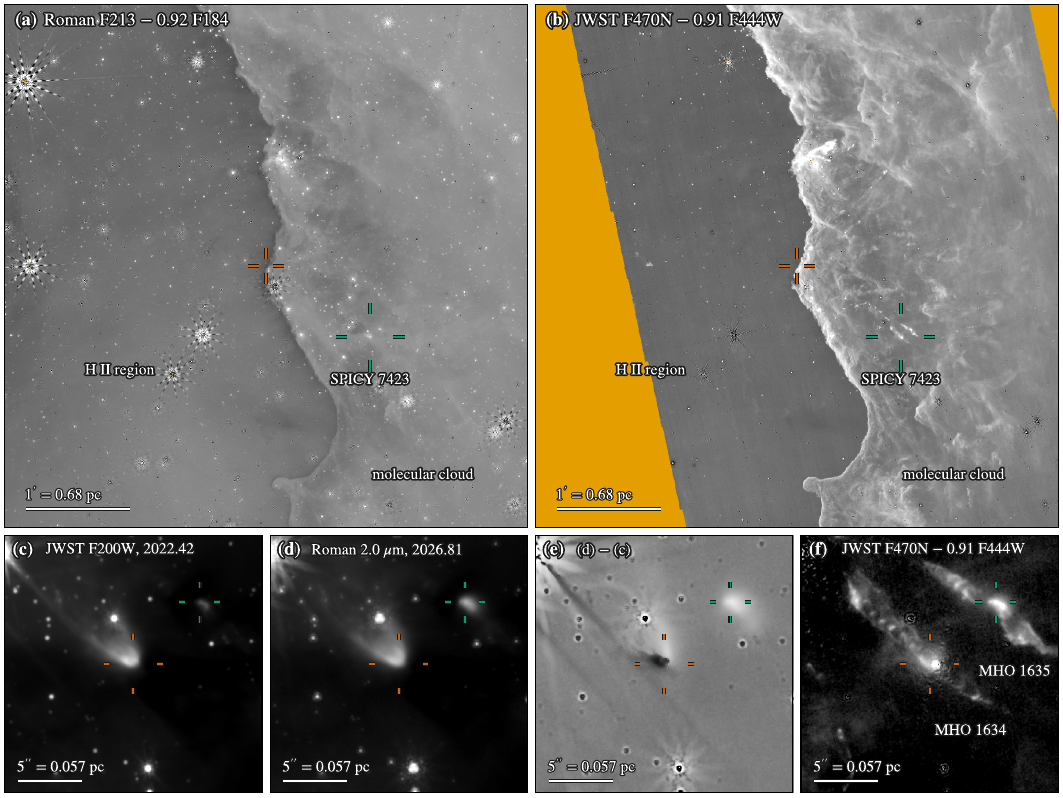}
\caption{NGC~3324 in Roman (2026.81) and JWST (2022.42) on the Roman grid, north up and east left. (a) Roman F213\,$-$\,0.92\,F184 and (b) JWST F470N\,$-$\,0.91\,F444W of the western rim, with asinh stretches symmetric about the median. Red crosshair: frame centre; green crosshair: SPICY~7423; gold: pixels without JWST data. (c)--(f) The surroundings of SPICY~7423, at the red crosshair: (c) JWST F200W smoothed to the Roman resolution and divided by the ratio of the fluxes of the SPICY~7423 cavity in the two images; (d) Roman at 2.0\um, the geometric mean of F184 and F213; (e) the difference (d)\,$-$\,(c), with a stretch symmetric about zero; (f) JWST F470N\,$-$\,0.91\,F444W, with the jets MHO~1634 and MHO~1635 labelled near their south-western ends. MHO~1634 runs through SPICY~7423, and MHO~1635 parallel to it through the MHO~1635 nebula at the green crosshair. In (e) stars leave rings where the two resolutions differ on the smallest scales, and the apex of the SPICY~7423 cavity is about 10\% fainter than in the scaled JWST image, comparable to the 9\% by which the cavity changed relative to the stars (Section~\ref{sec:bright}).}
\label{fig:n3324}
\end{figure*}

In the Roman map F213\,$-$\,0.92\,F184 of the rim (Figure~\ref{fig:n3324}a), the ionized gas is dark because F184 includes Pa$\alpha$. The photodissociation region (PDR) behind the front is bright in scattered light and in \Htwo, which ultraviolet fluorescence and the heating of the gas excite there \citep{Hollenbach1997}, so the front appears as a sharp boundary. The JWST map of the 4.69\um\ \Htwo\ line (Figure~\ref{fig:n3324}b) shows the same pattern, and in cells of 1.1\arcsec\ with the stars masked the two maps have a rank correlation of 0.80. To compare the positions of the front we located the steepest gradient along 43 strips of 4.4\arcsec\ in right ascension. In 22 strips the steepest gradients fall on different ridges, as can happen for maps of different \Htwo\ lines, one of them with Pa$\alpha$ subtracted. In the other 21 the two maps place the front within 2\arcsec\ of each other, and the median offset places the Roman front 0.22\arcsec\ west of the JWST front, with a scatter of 0.16\arcsec, about one resolution element.

\subsection{SPICY 7423 and the jets MHO 1634 and MHO 1635}\label{sec:spicy}

SPICY~7423 is a Class~I protostar candidate of the Spitzer/IRAC Candidate YSO catalogue \citep[SPICY;][]{Kuhn2021}. \citet{Reiter2022} identified it as the source of the \Htwo\ jet MHO~1634, numbered in the catalogue of molecular hydrogen emission-line objects \citep{Davis2010}, and proposed a mid-infrared source 7\arcsec\ to the north-west, J103646.7$-$583805, as the source of the parallel jet MHO~1635. In Roman F213 SPICY~7423 sits at the apex of a cometary nebula about 6\arcsec\ long, the SPICY~7423 cavity, which opens to the north-east along the north-eastern lobe of MHO~1634 (Figure~\ref{fig:n3324}d). The knot chains of both jets, bright in the JWST map of the 4.69\um\ line (Figure~\ref{fig:n3324}f), are below the detection limit of the Roman line map, in which the broad F213 band dilutes the 2.12\um\ line with continuum. The cavity, however, is the same in both telescopes: in JWST F200W at the Roman resolution it has the same position angle within 4\arcdeg\ and the same length within 0.2\arcsec\ at three brightness levels, and the two images correlate at 0.98 within 6\arcsec\ of the star. Roman shows it up to 0.5\arcsec\ wider.

\subsection{The MHO 1635 nebula brightened}\label{sec:bright}

A compact nebula 7\arcsec\ north-west of SPICY~7423, 0.8\arcsec\ from the published position of the source of MHO~1635, is far brighter relative to the SPICY~7423 cavity in the Roman images than in the JWST images (Figure~\ref{fig:n3324}c--e). We call it the MHO~1635 nebula. It is resolved in both years, measuring $1.4\arcsec\times0.8\arcsec$ at a quarter of its peak in Roman and $1.2\arcsec\times0.7\arcsec$ in JWST, and we measured it and the cavity in fixed apertures in every band (Table~\ref{tab:nebula}). At 2\um\ the nebula-to-cavity ratio was $0.034\pm0.008$ in JWST F200W in 2022 June. In 2026 October it is 0.22 in Roman F184 and 0.27 in F213. For a direct comparison we formed the geometric mean of the Roman F184 and F213 images, which spans the wavelengths of F200W, and scaled it and the F200W image to the same 49 field stars. Relative to the stars the nebula brightened by a factor of 8.0, and relative to the cavity, which itself changed by 9\%, by 7.3.

The scaling to the stars assumes stellar colours, whereas the nebula is very red: a power law $F_\nu\propto\lambda^{\alpha}$ fitted to its 2026 fluxes in F158, F184 and F213 gives $\alpha=5.8\pm0.2$. Through the filter curves of the SVO Filter Profile Service \citep{Rodrigo2012,Rodrigo2024}, the geometric mean of F184 and F213 reads 6\% lower relative to the stars than F200W would for this spectrum, and 15\% lower if the nebula was redder in 2022. With the correction for the 2026 spectrum, the nebula brightened at 2\um\ by a factor of $8.5\pm2.1$ ($2.3\pm0.3$\,mag). The error comes from the faint 2022 detection, whose signal-to-noise ratio is 4; because that flux is the denominator, the distribution of the factor is skewed, with a 68\% interval of 6.8--11.3 and a 2$\sigma$ lower limit of 5.7. An aperture placed independently on the same images during the archival search of Appendix~\ref{app:blind} gives 7.7 (68\% interval 5.4--10.9) with the same correction.

\begin{deluxetable}{llcccr}
\tabletypesize{\footnotesize}
\tablecaption{The MHO 1635 nebula relative to the SPICY 7423 cavity\label{tab:nebula}}
\tablehead{\colhead{Telescope} & \colhead{Epoch} & \colhead{Filter} & \colhead{$\lambda_{\rm piv}$} & \colhead{Nebula/cavity} & \colhead{S/N} \\
\colhead{} & \colhead{} & \colhead{} & \colhead{($\mu$m)} & \colhead{} & \colhead{}}
\startdata
JWST & 2022.42 & F200W & 1.99 & $0.034\pm0.008$ & 4 \\
JWST & 2022.42 & F335M & 3.36 & $0.03\pm0.03$ & 1 \\
JWST & 2022.42 & F444W & 4.40 & $0.098\pm0.003$ & 29 \\
JWST & 2022.42 & F470N & 4.71 & $0.189\pm0.003$ & 58 \\
\hline
Roman & 2026.81 & F129 & 1.29 & $0.04\pm0.02$ & 2 \\
Roman & 2026.81 & F158 & 1.58 & $0.113\pm0.009$ & 13 \\
Roman & 2026.81 & F184 & 1.84 & $0.221\pm0.012$ & 19 \\
Roman & 2026.81 & F213 & 2.12 & $0.272\pm0.005$ & 57 \\

\enddata
\tablecomments{Flux of the nebula in an aperture of 0.99\arcsec\ radius divided by that of the SPICY~7423 cavity in an aperture of 1.98\arcsec\ radius, both after subtracting the background in an annulus of 2.5 to 3.5 aperture radii. $\lambda_{\rm piv}$: pivot wavelength. S/N: signal-to-noise ratio of the nebula flux. Scaled to 49 field stars measured in both images, JWST F200W in 2022 against the geometric mean of Roman F184 and F213 in 2026, the nebula brightened by a factor of 8.0 (7.2--8.5 for the 16--84\% range of the stellar ratios), and by $8.5\pm2.1$ after the correction for its colour (Section~\ref{sec:bright}).}
\end{deluxetable}

The brightening is in the continuum. F184 includes Pa$\alpha$, and F213 the 2.12\um\ line of \Htwo\ and Br$\gamma$, yet the power law fits the three 2026 fluxes with $\chi^2=2.7$ for one degree of freedom. Line emission above it supplies at most 22\% of F184 and 31\% of F213 (2$\sigma$), and even at these limits the continuum brightened sixfold. The 2022 nebula, by contrast, was bright in the 4.69\um\ line of \Htwo: its ratio to the cavity is twice as high in F470N as in F444W. For excitation temperatures of 1500--3000\,K and a K-band extinction $A_K\le3$\,mag \citep{Wolniewicz1998}, the 2.12\um\ line that this implies would have supplied between a tenth and all of the faint F200W flux, and to that extent the continuum brightened by more than the factor we measure.

\subsection{Accretion outburst or clearing}\label{sec:what}

Because the whole nebula brightened in scattered continuum, more light reached it from the embedded source: either the source itself brightened, or material that shadowed the nebula near the source cleared. A clearing would need the extinction toward the nebula to fall by about 17\,mag in visual extinction, $A_V$ \citep{Cardelli1989}, within four years. We favour an accretion outburst, whose amplitude, 2.3\,mag at 2\um, is typical of outbursts of embedded protostars \citep{HartmannKenyon1996,ContrerasPena2017,Zakri2022,Fischer2023,Lucas2024}, although the photometry alone cannot exclude a clearing. Several such outbursts were discovered through the brightening of a nebula or of the protostar itself, among them McNeil's Nebula \citep{ReipurthAspin2004}, HOPS~383 \citep{Safron2015} and HOPS~373 \citep{Tobin2026}, and near-infrared variability is common among the young stellar objects of Carina \citep{Borissova2025}.

NEOWISE, the reactivation of the Wide-field Infrared Survey Explorer \citep{Wright2010,Mainzer2014}, observed the region twice a year until mid-2024. At its resolution of 6\arcsec\ it blends the source of MHO~1635 with SPICY~7423, 7\arcsec\ away. In 2022 the nebula gave 9\% of the flux of the blend at 4.4\um, so an 8.5-fold brightening at 4.6\um\ would have brightened the blend by about half a magnitude and moved its centroid by 2.6\arcsec. Instead the blend was 0.2\,mag fainter at the last visit, in mid-2024, than in 2022, within the range of its brightness over ten years. If the outburst also raised the 4.6\um\ flux, it began between mid-2024 and 2026 October.

A K-band spectrum of the nebula at a resolving power of a few thousand is the most direct test. An accretion outburst imprints its signature on the light that the nebula scatters: Br$\gamma$ and CO bandhead emission if it resembles the outbursts of EX~Lupi, or the CO and water absorption of a hot accretion disk if it resembles FU~Orionis \citep{Fischer2023}. Cleared foreground material would instead leave the spectrum of a quiescent protostar, only brighter. The same spectrum would measure the \Htwo\ lines of the jet base, which our photometry can only bound.

\section{Discussion}\label{sec:discussion}

\subsection{New results and confirmations}\label{sec:show}

Most of the new results of this paper come from the four-year baseline to JWST (Table~\ref{tab:summary}). The brightening of the MHO~1635 nebula is a new detection, and if a spectrum confirms an accretion outburst, its source joins the few embedded protostars whose outbursts were found through a brightening nebula (Section~\ref{sec:what}). The motion of the extended \Htwo\ emission of BN/KL, slower than the knots and smaller beyond 60\arcsec\ from the origin than within 40\arcsec, measures the wakes of the explosion over the whole outflow, where earlier proper motions followed individual features; the kinematic ages of the knots support the deceleration that \citet{Lee2000} inferred. Both changes come from one image pair each, and because JWST has imaged star-forming regions since 2022, Roman images will give such baselines of four years and more over entire regions. The confirmations show what the broad Roman bands keep and what they mix: the shapes and orientations of disks, fronts and flows match those in HST and JWST images, while F062 adds starlight that fills small silhouettes and F213 dilutes faint \Htwo\ knots with continuum.

\newcommand{\resultcell}[1]{\parbox[t]{105mm}{\raggedright #1\strut}}
\newcommand{\statuscell}[1]{\parbox[t]{55mm}{\raggedright #1\strut}}
\begin{deluxetable*}{lcl}
\tabletypesize{\footnotesize}
\tablewidth{0pt}
\tablecaption{New results and confirmations of published results\label{tab:summary}}
\tablehead{\colhead{Result} & \colhead{Section} & \colhead{Status}}
\startdata
\resultcell{Nebula at the base of MHO~1635 brightened at 2\um\ by $8.5\pm2.1$, in scattered continuum} & \ref{sec:bright} & \statuscell{New detection} \\
\resultcell{Extended \Htwo\ emission of BN/KL moved outward at $31\pm7$\,\kmps} & \ref{sec:h2motion} & \statuscell{New measurement} \\
\resultcell{Seven \FeII\ knots move at 106--201\,\kmps; kinematic ages 960--1370\,yr} & \ref{sec:knots} & \statuscell{New measurement; deceleration supports \citet{Lee2000}} \\
\resultcell{SMZ~27 and 28 may share one chain of three \Htwo\ knots} & \ref{sec:flows} & \statuscell{Possible new association} \\
\resultcell{125-051 faded in [\ion{O}{1}] to $0.67\pm0.10$ of its 1995 flux} & \ref{sec:hst} & \statuscell{New candidate} \\
\resultcell{Roman resolves 70 of the 219 atlas objects} & \ref{sec:atlas} & \statuscell{New Roman measurement} \\
\resultcell{Major axes of eight silhouette disks $0.10\pm0.03''$ longer in Roman F062 than in HST at the same resolution} & \ref{sec:sil} & \statuscell{New Roman measurement} \\
\hline
\resultcell{Seven of these eight disks agree in orientation with HST within 2\arcdeg} & \ref{sec:sil} & \statuscell{Confirms \citet{Ricci2008}} \\
\resultcell{114-426 turns from a silhouette into a bipolar reflection nebula with wavelength} & \ref{sec:sil} & \statuscell{Confirms \citet{McCaughrean1998,Ballering2025}} \\
\resultcell{Four flows have knot chains or cavities within 12\arcdeg\ of the catalogued axes} & \ref{sec:flows} & \statuscell{Confirms \citet{Stanke2002}} \\
\resultcell{Five optical Herbig--Haro features move at 100--210\,\kmps} & \ref{sec:hst} & \statuscell{Confirms \citet{Doi2002}} \\
\resultcell{Photodissociation front 0.22$''$ from JWST (median) in the 21 of 43 strips with the same ridge} & \ref{sec:rim} & \statuscell{Confirms \citet{Pontoppidan2022}} \\
\resultcell{SPICY~7423 cavity along the lobe of MHO~1634} & \ref{sec:spicy} & \statuscell{Confirms \citet{Reiter2022}} \\
\resultcell{Archival pairs recover known motions and a known variable} & \ref{app:blind} & \statuscell{Confirms \citet{Doi2002,Rebull2015}} \\

\enddata
\tablecomments{Confirms: agrees with the published result cited. New detection: a change or object not reported before. New measurement or association: a first measurement of known objects, or a new link between them. Above the line, new results; below it, confirmations. Numbers as in the text and in Tables~\ref{tab:disks}--\ref{tab:nebula}.}
\end{deluxetable*}

In F062, the eight measured silhouette disks appear $0.10\pm0.03\arcsec$ longer than in smoothed HST images, and seven agree with HST in orientation within 2\arcdeg; disks smaller than about 270\,au merge with nebular filaments, and starlight fills the silhouette when the star outshines the nebula in F062. The ionization fronts of the larger proplyds are recognizable. At 2\um, \Htwo\ knots and outflow cavities stand out wherever the line or the red scattered light exceeds the stellar continuum, and JWST confirms that knots selected by their F213 excess are \Htwo\ emission. At the 2.35\,kpc of NGC~3324 the same images show photodissociation fronts and outflow cavities but not disks, and jet knots whose line is diluted in the broad F213 band fall below the detection limit.

\subsection{Limits set by the commissioning calibration}\label{sec:limits}

Sizes, orientations, positions and nebula-to-cavity ratios, each measured within one image, do not depend on the flux scale of the commissioning images, which is about 0.2\,mag fainter than 2MASS \citep{Skrutskie2006}, and the continuum factors of the line maps come from stars in the same images. The one Roman measurement that compares fluxes with another telescope, the brightening of the MHO~1635 nebula, scales JWST to Roman with field stars, so it depends on the colours of the stars and of the nebula (Section~\ref{sec:bright}) and not on the flux scale. The misalignment of the visit coadds would have blurred structure on the scale of the resolution, and after our fit it is a tenth of the resolution. Saturation that the products do not flag corrupts the cores of stars brighter than about 13.5\,mag in F213. We masked those pixels, and together with diffraction spikes and detector artefacts they make 24 of the 219 atlas objects unusable. The photometry of point sources scatters between visits by more than 0.3\,mag in 13\% of the pairs of F158 measurements, against about 1\% in F213, so the near-infrared colours of point sources, from which disk fractions are usually measured \citep{Hillenbrand1998,Megeath2012}, need the final calibration.

\subsection{Outlook}\label{sec:outlook}

The Galactic Plane Survey will image the Carina complex, NGC~3324 included, in F129, F158, F184 and F213 \citep{RGPS2025}. It will give the MHO~1635 nebula a second epoch, which will show whether it fades on the timescale of an outburst, and in other young clusters it can repeat the near-infrared measurements of this paper: \Htwo\ knots and cavities, photodissociation fronts and variable nebulae. The survey does not include F062, the band of our silhouette and proplyd measurements, which therefore need other Roman programmes; a 30-day survey of the ONC has been proposed \citep{Limbach2023,SoaresFurtado2024}. Repeated Roman images will also measure the proper motions of the jets of Carina, which HST has measured for a few of them \citep{Reiter2017}. In F062 the measured resolution, 0.17\arcsec, is set mostly by the 0.11\arcsec\ pixels, because the diffraction limit of the 2.4\,m telescope at 0.6\um\ is about 0.06\arcsec, so images reconstructed from dithered exposures \citep{Albrow2025} would sharpen silhouettes and fronts the most.

\section{Conclusions}\label{sec:conclusions}

We compared the first public Roman images of the Orion Nebula and NGC~3324 with HST and JWST images of the same objects at a common resolution.

\begin{enumerate}
\item New: in NGC~3324 a nebula at the base of the jet MHO~1635 brightened at 2\um\ by a factor of $8.5\pm2.1$ between 2022 and 2026, mostly in scattered continuum. We favour an accretion outburst of its source, which a K-band spectrum can test.
\item New: between 2022 and 2026 the extended \Htwo\ emission of the BN/KL outflow moved outward at a median $31\pm7$\,\kmps, about a quarter of the median speed, 130\,\kmps, of the seven compact \FeII\ knots with reproducible motions. If the knots were ejected in AD~1475, their kinematic ages imply that they have decelerated, which supports the inference of \citet{Lee2000}.
\item Possible new association: one chain of three knots, which is \Htwo\ emission in JWST, may belong to both of the catalogued flows SMZ~27 and 28 of \citet{Stanke2002}, 12\arcsec\ apart.
\item Roman measurements of known objects: Roman resolves 70 of the 219 objects of the HST atlas of the ONC (between 46 and 85 from the Roman images alone), among them 13 silhouette disks. In the eight disks whose central stars do not outshine the silhouette in F062, the major axes exceed those of HST H$\alpha$ images at the Roman resolution by $0.10\pm0.03\arcsec$.
\item Confirmations: seven of these eight disks agree with HST in orientation within 2\arcdeg. At four of nine catalogued \Htwo\ flows in Orion~A, Roman shows knot chains or cavities within 12\arcdeg\ of the catalogued axes. HST images of 1995 and 2000 give 100--210\,\kmps\ for five optical Herbig--Haro features, in agreement with \citet{Doi2002}. In NGC~3324 the Roman photodissociation front lies 0.22\arcsec\ west of the JWST front in the median of the 21 of 43 strips where both maps select the same ridge.
\end{enumerate}

\begin{acknowledgments}
We used observations from the NASA Nancy Grace Roman Space Telescope (commissioning programmes 1083 and 1059), the NASA/ESA Hubble Space Telescope and the NASA/ESA/CSA James Webb Space Telescope. We obtained these data from the Mikulski Archive for Space Telescopes (MAST) at the Space Telescope Science Institute, operated by the Association of Universities for Research in Astronomy, Inc., under NASA contracts NAS5-26555 for Roman and HST and NAS5-03127 for JWST. We thank the JWST Early Release Observations team for developing programme 2731 with no exclusive access period. We used data from the ESA mission Gaia (\url{https://www.cosmos.esa.int/gaia}), processed by the Gaia Data Processing and Analysis Consortium (DPAC, \url{https://www.cosmos.esa.int/web/gaia/dpac/consortium}); funding for the DPAC has been provided by national institutions, in particular the institutions participating in the Gaia Multilateral Agreement. This work is based in part on observations made with the Spitzer Space Telescope, which was operated by the Jet Propulsion Laboratory, California Institute of Technology under a contract with NASA. This publication makes use of data products from NEOWISE, a project of the Jet Propulsion Laboratory/California Institute of Technology funded by the Planetary Science Division of the National Aeronautics and Space Administration, and of the NASA/IPAC Infrared Science Archive, which is funded by the National Aeronautics and Space Administration and operated by the California Institute of Technology. This work also uses the Two Micron All Sky Survey, a joint project of the University of Massachusetts and the Infrared Processing and Analysis Center at the California Institute of Technology, funded by NASA and the National Science Foundation. This research has made use of the SVO Filter Profile Service ``Carlos Rodrigo'', funded by MCIN/AEI/10.13039/501100011033/ through grant PID2023-146210NB-I00, and of NASA's Astrophysics Data System. NPB acknowledges International University, VNU-HCM for supporting this study. E. L. M. acknowledges support from the European Research Council (ERC) under the European Union's Horizon Europe programme through the Advanced Grant SUBSTELLAR (grant agreement No. 101054354).

\textit{Data availability.} The Roman WFI level-3 visit coadds are available at MAST under commissioning programmes 1083 (Orion, 2026 October 8) and 1059 (NGC~3324, 2026 October 23). Table~\ref{tab:obs} lists the filters. We used the JWST NIRCam level-3 mosaics from MAST for programme 1256 (Orion, F140M, F162M, F182M and F212N, \dataset[doi:10.17909/vjys-x251]{https://doi.org/10.17909/vjys-x251}) and programme 2731 (NGC~3324, observation 001, target 017, F187N, F200W, F335M, F444W and F470N). The latter observations are part of the JWST Early Release Observations (source data, \dataset[doi:10.17909/5grb-kg04]{https://doi.org/10.17909/5grb-kg04}). The HST data at MAST comprise the ACS/WFC F658N multi-visit mosaics of the Hubble Advanced Products, WFPC2 programmes 5469, 5976, 8121 and 8324 and, for Appendix~\ref{app:blind}, WFPC2 programme 5085 and ACS/WFC programmes 10246 and 13826. The other images searched in Appendix~\ref{app:blind} are available at MAST and, for Spitzer, at the NASA/IPAC Infrared Science Archive (IRSA). Gaia DR3 is available from the ESA Gaia archive, the NEOWISE single-exposure source table from IRSA (\dataset[doi:10.26131/IRSA144]{https://doi.org/10.26131/IRSA144}) \citep{Mainzer2014}, and the filter curves from the SVO Filter Profile Service. Machine-readable versions of Tables~1--9, the classifications of all 219 atlas objects and the data for the plots in Figures~1 and~5 accompany this article.

\textit{AI disclosure.} AI tools were used for code generation and manuscript editing. The authors take full responsibility for the content.
\end{acknowledgments}

\facilities{Roman (WFI), HST (ACS, WFPC2), JWST (NIRCam), Spitzer (IRAC), Gaia, 2MASS, WISE, NEOWISE, MAST, IRSA}

\software{romancal \citep{romancal}, astropy \citep{Astropy2013,Astropy2018,Astropy2022}, astroquery \citep{Ginsburg2019}, NumPy \citep{Harris2020}, SciPy \citep{Virtanen2020}, Matplotlib \citep{Hunter2007}, scikit-image \citep{vanderWalt2014}, reproject}

\appendix

\section{Known motions and brightness changes recovered in a search of archival image pairs}\label{app:blind}

Differences in resolution, registration and passband between two images can mimic a proper motion or a brightening. To test whether comparisons of the kind made in this paper find real changes, we searched archival images of 12 star-forming fields, among them Orion BN/KL and NGC~3324, without reference to catalogued motions or variables. We aligned 96 pairs of images, taken mainly with Spitzer, HST, JWST and Roman over baselines of up to 32\,yr, to Gaia DR3 stars, matched their resolutions, scaled their fluxes on field stars and inspected 883 panels of 45\arcsec\ visually as blinked pairs and difference images. Artificial moving or brightening sources had been inserted into some panels beforehand, and the inspection found 30 of 33. We then measured each of the 233 flagged features in the original images by fitting the first-epoch image of the feature to the second epoch with a free flux scale, shift and local background, with the alignment error taken from Gaia stars within 20--60\arcsec. In 220 cases the fit could not separate a real change from differences in the point-spread function, in the calibration of extended emission or in the mixture of lines within a filter, whereas the other 13 flags are confirmed. Some flags contain more than one object, and together they hold seven Herbig--Haro features, five stars and two variable objects, all previously known objects; one of the changes, the brightening of the MHO~1635 nebula, is new.

In Orion we recover seven features of \citet{Doi2002} in HH~205, 602, 603, 604 and 608 (Table~\ref{tab:blind}). The eight motions, measured in [\ion{O}{1}], [\ion{N}{2}] and the F775W band over 5--10.4\,yr, differ from the speeds of \citet{Doi2002} by at most 1.5$\sigma$ once their accuracy of 10\,\kmps\ is included, and from their position angles by at most 12\arcdeg. Because the 2004--2015 motion of HH~205 uses only images taken after that study, it is independent of theirs, and it gives $260\pm36$\,\kmps\ against their 238\,\kmps. Feature 133-053 is also in Table~\ref{tab:hh}, where we measured it in [\ion{S}{2}] by cross-correlation; the template fit in [\ion{O}{1}] gives $84\pm10$\,\kmps\ against $100\pm29$\,\kmps\ there. Outside Orion, five Gaia DR3 field stars in NGC~3324 and M16 move within 1$\sigma$ of their catalogue proper motions. The young star SSTYSV~J032910.70+311820.9 in NGC~1333 faded between 2004 and 2013 by $2.5\pm0.3$\,mag at 3.6\um\ and $1.8\pm0.1$\,mag at 4.5\um\ in an aperture of 2.5\arcsec. \citet{Rebull2015} found a similar fading with point-source photometry, 2.2 and 1.5\,mag between the cryogenic mission and the YSOVAR campaign of the warm mission, the largest such change in their survey. In NGC~3324 the search found the brightening of the MHO~1635 nebula, by a factor of 7.7 (Section~\ref{sec:bright}).

\begin{deluxetable*}{llllccccc}
\tabletypesize{\footnotesize}
\tablecaption{Herbig--Haro motions in Orion recovered by the search of archival image pairs\label{tab:blind}}
\tablehead{\colhead{Feature} & \colhead{Object} & \colhead{Filter} & \colhead{Epochs} & \colhead{$\mu$} & \colhead{PA} & \colhead{$v$} & \colhead{$v_{\rm D02}$} & \colhead{PA$_{\rm D02}$} \\
\colhead{} & \colhead{} & \colhead{} & \colhead{} & \colhead{(\masyr)} & \colhead{(deg)} & \colhead{(\kmps)} & \colhead{(\kmps)} & \colhead{(deg)}}
\startdata
133-053 & HH~602 & F631N ([\ion{O}{1}]) & 1995--2000 & $45.3\pm5.4$ & $346\pm8$ & $84\pm10$ & 83 & 342 \\
126-146 & HH~604 & F631N ([\ion{O}{1}]) & 1995--2000 & $59.6\pm7.1$ & $332\pm7$ & $110\pm13$ & 123 & 327 \\
120-144 & HH~604 & F631N ([\ion{O}{1}]) & 1995--2000 & $35.3\pm2.6$ & $327\pm12$ & $65\pm5$ & 70 & 315 \\
133-129 & HH~608 & F631N ([\ion{O}{1}]) & 1995--2000 & $33.9\pm4.9$ & $77\pm14$ & $63\pm9$ & 70 & 77 \\
114-132 & HH~608 & F658N ([\ion{N}{2}]) & 1994--2004 & $54.6\pm4.5$ & $286\pm4$ & $101\pm8$ & 84 & 281 \\
115-107 & HH~603 & F658N ([\ion{N}{2}]) & 1994--2004 & $82.8\pm7.2$ & $313\pm5$ & $153\pm13$ & 150 & 322 \\
117-024 & HH~205 & F658N ([\ion{N}{2}]) & 1994--2004 & $159.4\pm19.4$ & $336\pm3$ & $295\pm36$ & 238 & 332 \\
117-024 & HH~205 & F775W & 2004--2015 & $140.5\pm19.4$ & $338\pm3$ & $260\pm36$ & 238 & 332 \\

\enddata
\tablecomments{Motions between HST WFPC2 (1994, 1995, 2000) and ACS/WFC (2004, 2015) images of the same filter, in the Gaia DR3 frame, in which the cluster stars move by 1.4\,\masyr. Features are named by their coordinates \citep{ODell1994}, objects as in \citet{Doi2002}. PA: position angle, east of north. $v$: speed at 390\,pc. $v_{\rm D02}$, PA$_{\rm D02}$: speed and position angle of \citet{Doi2002}, in [\ion{S}{2}] except for 114-132 ([\ion{N}{2}]), with speeds scaled from 460 to 390\,pc. The WFPC2 images are among those that they used.}
\end{deluxetable*}

\bibliographystyle{aasjournalv7}
\bibliography{refs}

\begin{thebibliography}{}
\expandafter\ifx\csname natexlab\endcsname\relax\def\natexlab#1{#1}\fi
\providecommand{\url}[1]{\href{#1}{#1}}
\providecommand{\dodoi}[1]{doi:~\href{http://doi.org/#1}{\nolinkurl{#1}}}
\providecommand{\doeprint}[1]{\href{http://ascl.net/#1}{\nolinkurl{http://ascl.net/#1}}}
\providecommand{\doarXiv}[1]{\href{https://arxiv.org/abs/#1}{\nolinkurl{https://arxiv.org/abs/#1}}}

\bibitem[{R. {Akeson} {et~al.}(2019){Akeson}, {Armus}, {Bachelet}, {Bailey},
  {Bartusek}, {Bellini}, {Benford}, {Bennett}, {et~al.}}]{Akeson2019}
{Akeson}, R., {Armus}, L., {Bachelet}, E., {et~al.} 2019, \bibinfo{title}{{The
  Wide Field Infrared Survey Telescope: 100 Hubbles for the 2020s},} arXiv
  e-prints, arXiv:1902.05569, \dodoi{10.48550/arXiv.1902.05569}

\bibitem[{M.~D. {Albrow}(2025){Albrow}}]{Albrow2025}
{Albrow}, M.~D. 2025, \bibinfo{title}{{Dazzle: Oversampled Image Reconstruction
  and Difference-imaging Photometry for the Nancy Grace Roman Space
  Telescope},} \aj, 169, 297, \dodoi{10.3847/1538-3881/adc9a1}

\bibitem[{D.~A. {Allen} \& M.~G. {Burton}(1993){Allen} \& {Burton}}]{Allen1993}
{Allen}, D.~A., \& {Burton}, M.~G. 1993, \bibinfo{title}{{Explosive ejection of
  matter associated with star formation in the Orion nebula},} \nat, 363, 54,
  \dodoi{10.1038/363054a0}

\bibitem[{P. {Amiot} {et~al.}(2026){Amiot}, {Bern{\'e}}, {Schroetter},
  {Robberto}, {Haworth}, {Boersma}, {Dartois}, {Fuente}, {et~al.}}]{Amiot2026}
{Amiot}, P., {Bern{\'e}}, O., {Schroetter}, I., {et~al.} 2026,
  \bibinfo{title}{{PDRs4All. XVIII. JWST-NIRCam photometric properties of
  protoplanetary disks in the Orion Nebula Cluster},} \aap, 708, A111,
  \dodoi{10.1051/0004-6361/202558551}

\bibitem[{M.-L. {Aru} {et~al.}(2024){Aru}, {Mauc{\'o}}, {Manara}, {Haworth},
  {Facchini}, {McLeod}, {Miotello}, {Petr-Gotzens}, {et~al.}}]{Aru2024}
{Aru}, M.-L., {Mauc{\'o}}, K., {Manara}, C.~F., {et~al.} 2024,
  \bibinfo{title}{{Kaleidoscope of irradiated disks: MUSE observations of
  proplyds in the Orion Nebula Cluster. I. Sample presentation and ionization
  front sizes},} \aap, 687, A93, \dodoi{10.1051/0004-6361/202349004}

\bibitem[{{Astropy Collaboration} {et~al.}(2013){Astropy Collaboration},
  {Robitaille}, {Tollerud}, {Greenfield}, {Droettboom}, {Bray}, {Aldcroft},
  {Davis}, {et~al.}}]{Astropy2013}
{Astropy Collaboration}, {Robitaille}, T.~P., {Tollerud}, E.~J., {et~al.} 2013,
  \bibinfo{title}{{Astropy: A community Python package for astronomy},} \aap,
  558, A33, \dodoi{10.1051/0004-6361/201322068}

\bibitem[{{Astropy Collaboration} {et~al.}(2018){Astropy Collaboration},
  {Price-Whelan}, {Sip{\H{o}}cz}, {G{\"u}nther}, {Lim}, {Crawford}, {Conseil},
  {Shupe}, {et~al.}}]{Astropy2018}
{Astropy Collaboration}, {Price-Whelan}, A.~M., {Sip{\H{o}}cz}, B.~M., {et~al.}
  2018, \bibinfo{title}{{The Astropy Project: Building an Open-science Project
  and Status of the v2.0 Core Package},} \aj, 156, 123,
  \dodoi{10.3847/1538-3881/aabc4f}

\bibitem[{N.~P. {Ballering} {et~al.}(2025){Ballering}, {Cleeves}, {Boyden},
  {McCaughrean}, {Gross}, \& {Pearson}}]{Ballering2025}
{Ballering}, N.~P., {Cleeves}, L.~I., {Boyden}, R.~D., {et~al.} 2025,
  \bibinfo{title}{{Water Ice in the Edge-on Orion Silhouette Disk 114--426 from
  JWST NIRCam Images},} \apj, 979, 110, \dodoi{10.3847/1538-4357/ad9b7a}

\bibitem[{J. {Bally}(2016){Bally}}]{Bally2016}
{Bally}, J. 2016, \bibinfo{title}{{Protostellar Outflows},} \araa, 54, 491,
  \dodoi{10.1146/annurev-astro-081915-023341}

\bibitem[{J. {Bally} {et~al.}(2011){Bally}, {Cunningham}, {Moeckel}, {Burton},
  {Smith}, {Frank}, \& {Nordlund}}]{Bally2011}
{Bally}, J., {Cunningham}, N.~J., {Moeckel}, N., {et~al.} 2011,
  \bibinfo{title}{{Explosive Outflows Powered by the Decay of Non-hierarchical
  Multiple Systems of Massive Stars: Orion BN/KL},} \apj, 727, 113,
  \dodoi{10.1088/0004-637x/727/2/113}

\bibitem[{J. {Bally} {et~al.}(2017){Bally}, {Ginsburg}, {Arce}, {Eisner},
  {Youngblood}, {Zapata}, \& {Zinnecker}}]{Bally2017}
{Bally}, J., {Ginsburg}, A., {Arce}, H., {et~al.} 2017, \bibinfo{title}{{The
  ALMA View of the OMC1 Explosion in Orion},} \apj, 837, 60,
  \dodoi{10.3847/1538-4357/aa5c8b}

\bibitem[{J. {Bally} {et~al.}(2020){Bally}, {Ginsburg}, {Forbrich}, \&
  {Vargas-Gonz{\'a}lez}}]{Bally2020}
{Bally}, J., {Ginsburg}, A., {Forbrich}, J., \& {Vargas-Gonz{\'a}lez}, J. 2020,
  \bibinfo{title}{{The Orion Protostellar Explosion and Runaway Stars
  Revisited: Stellar Masses, Disk Retention, and an Outflow from the
  Becklin--Neugebauer Object},} \apj, 889, 178,
  \dodoi{10.3847/1538-4357/ab65f2}

\bibitem[{J. {Bally} {et~al.}(2015){Bally}, {Ginsburg}, {Silvia}, \&
  {Youngblood}}]{Bally2015fingers}
{Bally}, J., {Ginsburg}, A., {Silvia}, D., \& {Youngblood}, A. 2015,
  \bibinfo{title}{{The Orion fingers: Near-IR adaptive optics imaging of an
  explosive protostellar outflow},} \aap, 579, A130,
  \dodoi{10.1051/0004-6361/201425073}

\bibitem[{J. {Bally} {et~al.}(2006){Bally}, {Licht}, {Smith}, \&
  {Walawender}}]{Bally2006}
{Bally}, J., {Licht}, D., {Smith}, N., \& {Walawender}, J. 2006,
  \bibinfo{title}{{Irradiated and Bent Jets in the Orion Nebula},} \aj, 131,
  473, \dodoi{10.1086/498265}

\bibitem[{J. {Bally} {et~al.}(2000){Bally}, {O'Dell}, \&
  {McCaughrean}}]{Bally2000}
{Bally}, J., {O'Dell}, C.~R., \& {McCaughrean}, M.~J. 2000,
  \bibinfo{title}{{Disks, Microjets, Windblown Bubbles, and Outflows in the
  Orion Nebula},} \aj, 119, 2919, \dodoi{10.1086/301385}

\bibitem[{J. {Bally} {et~al.}(1998){Bally}, {Sutherland}, {Devine}, \&
  {Johnstone}}]{Bally1998}
{Bally}, J., {Sutherland}, R.~S., {Devine}, D., \& {Johnstone}, D. 1998,
  \bibinfo{title}{{Externally Illuminated Young Stellar Environments in the
  Orion Nebula: Hubble Space Telescope Planetary Camera and Ultraviolet
  Observations},} \aj, 116, 293, \dodoi{10.1086/300399}

\bibitem[{O. {Bern{\'e}} {et~al.}(2024){Bern{\'e}}, {Habart}, {Peeters},
  {Schroetter}, {Canin}, {Sidhu}, {Chown}, {Bron}, {et~al.}}]{Berne2024}
{Bern{\'e}}, O., {Habart}, E., {Peeters}, E., {et~al.} 2024, \bibinfo{title}{{A
  far-ultraviolet--driven photoevaporation flow observed in a protoplanetary
  disk},} Science, 383, 988, \dodoi{10.1126/science.adh2861}

\bibitem[{A.~S. {Booth} {et~al.}(2026){Booth}, {Zhou}, {Kim}, {{\"O}berg},
  {Calahan}, {Pontoppidan}, {Haworth}, {Pascucci}, {et~al.}}]{Booth2026}
{Booth}, A.~S., {Zhou}, Q., {Kim}, J.~S., {et~al.} 2026,
  \bibinfo{title}{{JWST-MIRI's Multidimensional View of Mass Loss in the
  Irradiated Disks of NGC 1977},} \aj, 172, 205,
  \dodoi{10.3847/1538-3881/ae9a8f}

\bibitem[{J. {Borissova} {et~al.}(2025){Borissova}, {Kurtev}, {Escobar},
  {Alonso-Garc{\'\i}a}, {Medina}, {Osses}, {Guo}, {Lucas},
  {et~al.}}]{Borissova2025}
{Borissova}, J., {Kurtev}, R., {Escobar}, J., {et~al.} 2025,
  \bibinfo{title}{{Young Stellar Objects in the Carina Nebula: Near-infrared
  Variability and Spectroscopy},} \aj, 170, 135,
  \dodoi{10.3847/1538-3881/adeb7d}

\bibitem[{R.~D. {Boyden} \& J.~A. {Eisner}(2020){Boyden} \&
  {Eisner}}]{Boyden2020}
{Boyden}, R.~D., \& {Eisner}, J.~A. 2020, \bibinfo{title}{{Protoplanetary Disks
  in the Orion Nebula Cluster: Gas-disk Morphologies and Kinematics as Seen
  with ALMA},} \apj, 894, 74, \dodoi{10.3847/1538-4357/ab86b7}

\bibitem[{J.~A. {Cardelli} {et~al.}(1989){Cardelli}, {Clayton}, \&
  {Mathis}}]{Cardelli1989}
{Cardelli}, J.~A., {Clayton}, G.~C., \& {Mathis}, J.~S. 1989,
  \bibinfo{title}{{The relationship between infrared, optical, and ultraviolet
  extinction},} \apj, 345, 245, \dodoi{10.1086/167900}

\bibitem[{F. {Concha-Ram{\'\i}rez} {et~al.}(2019){Concha-Ram{\'\i}rez},
  {Wilhelm}, {Portegies Zwart}, \& {Haworth}}]{ConchaRamirez2019}
{Concha-Ram{\'\i}rez}, F., {Wilhelm}, M. J.~C., {Portegies Zwart}, S., \&
  {Haworth}, T.~J. 2019, \bibinfo{title}{{External photoevaporation of
  circumstellar discs constrains the time-scale for planet formation},} \mnras,
  490, 5678, \dodoi{10.1093/mnras/stz2973}

\bibitem[{C. {Contreras Pe{\~n}a} {et~al.}(2017){Contreras Pe{\~n}a}, {Lucas},
  {Minniti}, {Kurtev}, {Stimson}, {Navarro Molina}, {Borissova}, {Kumar},
  {et~al.}}]{ContrerasPena2017}
{Contreras Pe{\~n}a}, C., {Lucas}, P.~W., {Minniti}, D., {et~al.} 2017,
  \bibinfo{title}{{A population of eruptive variable protostars in VVV},}
  \mnras, 465, 3011, \dodoi{10.1093/mnras/stw2801}

\bibitem[{J.-C. {Cuillandre} {et~al.}(2025){Cuillandre}, {Bertin},
  {Bolzonella}, {Bouy}, {Gwyn}, {Isani}, {Kluge}, {Lai},
  {et~al.}}]{Cuillandre2025}
{Cuillandre}, J.-C., {Bertin}, E., {Bolzonella}, M., {et~al.} 2025,
  \bibinfo{title}{{Euclid: Early Release Observations -- Programme overview and
  pipeline for compact- and diffuse-emission photometry},} \aap, 697, A6,
  \dodoi{10.1051/0004-6361/202450803}

\bibitem[{C.~J. {Davis} {et~al.}(2010){Davis}, {Gell}, {Khanzadyan}, {Smith},
  \& {Jenness}}]{Davis2010}
{Davis}, C.~J., {Gell}, R., {Khanzadyan}, T., {Smith}, M.~D., \& {Jenness}, T.
  2010, \bibinfo{title}{{A general catalogue of molecular hydrogen
  emission-line objects (MHOs) in outflows from young stars},} \aap, 511, A24,
  \dodoi{10.1051/0004-6361/200913561}

\bibitem[{C.~J. {Davis} {et~al.}(2009){Davis}, {Froebrich}, {Stanke},
  {Megeath}, {Kumar}, {Adamson}, {Eisl{\"o}ffel}, {Gredel},
  {et~al.}}]{Davis2009}
{Davis}, C.~J., {Froebrich}, D., {Stanke}, T., {et~al.} 2009,
  \bibinfo{title}{{A census of molecular hydrogen outflows and their sources
  along the Orion A molecular ridge},} \aap, 496, 153,
  \dodoi{10.1051/0004-6361:200811096}

\bibitem[{T. {Doi} {et~al.}(2002){Doi}, {O'Dell}, \& {Hartigan}}]{Doi2002}
{Doi}, T., {O'Dell}, C.~R., \& {Hartigan}, P. 2002, \bibinfo{title}{{Internal
  Velocities in the Orion Nebula: Large Proper-Motion Features},} \aj, 124,
  445, \dodoi{10.1086/341044}

\bibitem[{J.~A. {Eisner} {et~al.}(2018){Eisner}, {Arce}, {Ballering}, {Bally},
  {Andrews}, {Boyden}, {Francesco}, {Fang}, {et~al.}}]{Eisner2018}
{Eisner}, J.~A., {Arce}, H.~G., {Ballering}, N.~P., {et~al.} 2018,
  \bibinfo{title}{{Protoplanetary Disk Properties in the Orion Nebula Cluster:
  Initial Results from Deep, High-resolution ALMA Observations},} \apj, 860,
  77, \dodoi{10.3847/1538-4357/aac3e2}

\bibitem[{W.~J. {Fischer} {et~al.}(2023){Fischer}, {Hillenbrand}, {Herczeg},
  {Johnstone}, {K{\'o}sp{\'a}l}, \& {Dunham}}]{Fischer2023}
{Fischer}, W.~J., {Hillenbrand}, L.~A., {Herczeg}, G.~J., {et~al.} 2023,
  \bibinfo{title}{{Accretion Variability as a Guide to Stellar Mass Assembly},}
  in Astronomical Society of the Pacific Conference Series, Vol. 534,
  Protostars and Planets VII, ed. S.~{Inutsuka}, Y.~{Aikawa}, T.~{Muto},
  K.~{Tomida}, \& M.~{Tamura}, 355, \dodoi{10.48550/arXiv.2203.11257}

\bibitem[{D. {Froebrich} {et~al.}(2011){Froebrich}, {Davis}, {Ioannidis},
  {Gledhill}, {Takami}, {Chrysostomou}, {Drew}, {Eisl{\"o}ffel},
  {et~al.}}]{Froebrich2011}
{Froebrich}, D., {Davis}, C.~J., {Ioannidis}, G., {et~al.} 2011,
  \bibinfo{title}{{UWISH2 - the UKIRT Widefield Infrared Survey for H2},}
  \mnras, 413, 480, \dodoi{10.1111/j.1365-2966.2010.18149.x}

\bibitem[{{Gaia Collaboration} {et~al.}(2016){Gaia Collaboration}, {Prusti},
  {de Bruijne}, {Brown}, {Vallenari}, {Babusiaux}, {Bailer-Jones}, {Bastian},
  {et~al.}}]{Gaia2016}
{Gaia Collaboration}, {Prusti}, T., {de Bruijne}, J. H.~J., {et~al.} 2016,
  \bibinfo{title}{{The Gaia mission},} \aap, 595, A1,
  \dodoi{10.1051/0004-6361/201629272}

\bibitem[{{Gaia Collaboration} {et~al.}(2023){Gaia Collaboration}, {Vallenari},
  {Brown}, {Prusti}, {de Bruijne}, {Arenou}, {Babusiaux}, {Biermann},
  {et~al.}}]{Gaia2023}
{Gaia Collaboration}, {Vallenari}, A., {Brown}, A. G.~A., {et~al.} 2023,
  \bibinfo{title}{{Gaia Data Release 3. Summary of the content and survey
  properties},} \aap, 674, A1, \dodoi{10.1051/0004-6361/202243940}

\bibitem[{J.~P. {Gardner} {et~al.}(2023){Gardner}, {Mather}, {Abbott}, {Abell},
  {Abernathy}, {Abney}, {Abraham}, {Abraham}, {et~al.}}]{Gardner2023}
{Gardner}, J.~P., {Mather}, J.~C., {Abbott}, R., {et~al.} 2023,
  \bibinfo{title}{{The James Webb Space Telescope Mission},} \pasp, 135,
  068001, \dodoi{10.1088/1538-3873/acd1b5}

\bibitem[{A. {Ginsburg} {et~al.}(2019){Ginsburg}, {Sip{\H{o}}cz}, {Brasseur},
  {Cowperthwaite}, {Craig}, {Deil}, {Guillochon}, {Guzman}, {Liedtke}, {Lim},
  {Lockhart}, {Mommert}, {et~al.}}]{Ginsburg2019}
{Ginsburg}, A., {Sip{\H{o}}cz}, B.~M., {Brasseur}, C.~E., {et~al.} 2019,
  \bibinfo{title}{{astroquery: An Astronomical Web-querying Package in
  Python},} \aj, 157, 98, \dodoi{10.3847/1538-3881/aafc33}

\bibitem[{L. {G{\'o}mez} {et~al.}(2005){G{\'o}mez}, {Rodr{\'\i}guez},
  {Loinard}, {Lizano}, {Poveda}, \& {Allen}}]{Gomez2005}
{G{\'o}mez}, L., {Rodr{\'\i}guez}, L.~F., {Loinard}, L., {et~al.} 2005,
  \bibinfo{title}{{Dynamical Decay of a Massive Multiple System in Orion KL?},}
  \apj, 635, 1166, \dodoi{10.1086/497958}

\bibitem[{C. {G{\"o}ppl} \& T. {Preibisch}(2022){G{\"o}ppl} \&
  {Preibisch}}]{Goppl2022}
{G{\"o}ppl}, C., \& {Preibisch}, T. 2022, \bibinfo{title}{{Gaia EDR3 distances
  of the young stellar clusters in the extended Carina Nebula complex},} \aap,
  660, A11, \dodoi{10.1051/0004-6361/202142576}

\bibitem[{B. {Graham} {et~al.}(2026){Graham}, {Huwe}, {Schlafly},
  {et~al.}}]{romancal}
{Graham}, B., {Huwe}, P., {Schlafly}, E., {et~al.} 2026,
  {spacetelescope/romancal: romancal 1.2.0 (27Q1\_B24)}, Zenodo
  \dodoi{10.5281/zenodo.24117828}

\bibitem[{E. {Habart} {et~al.}(2024){Habart}, {Peeters}, {Bern{\'e}}, {Trahin},
  {Canin}, {Chown}, {Sidhu}, {Van De Putte}, {et~al.}}]{Habart2024}
{Habart}, E., {Peeters}, E., {Bern{\'e}}, O., {et~al.} 2024,
  \bibinfo{title}{{PDRs4All. II. JWST's NIR and MIR imaging view of the Orion
  Nebula},} \aap, 685, A73, \dodoi{10.1051/0004-6361/202346747}

\bibitem[{N.~M. {Habel} {et~al.}(2021){Habel}, {Megeath}, {Booker}, {Fischer},
  {Kounkel}, {Poteet}, {Furlan}, {Stutz}, {et~al.}}]{Habel2021}
{Habel}, N.~M., {Megeath}, S.~T., {Booker}, J.~J., {et~al.} 2021,
  \bibinfo{title}{{An HST Survey of Protostellar Outflow Cavities: Does
  Feedback Clear Envelopes?},} \apj, 911, 153, \dodoi{10.3847/1538-4357/abded8}

\bibitem[{C.~R. {Harris} {et~al.}(2020){Harris}, {Millman}, {van der Walt},
  {Gommers}, {Virtanen}, {Cournapeau}, {Wieser}, {Taylor},
  {et~al.}}]{Harris2020}
{Harris}, C.~R., {Millman}, K.~J., {van der Walt}, S.~J., {et~al.} 2020,
  \bibinfo{title}{{Array programming with NumPy},} \nat, 585, 357,
  \dodoi{10.1038/s41586-020-2649-2}

\bibitem[{L. {Hartmann} \& S.~J. {Kenyon}(1996){Hartmann} \&
  {Kenyon}}]{HartmannKenyon1996}
{Hartmann}, L., \& {Kenyon}, S.~J. 1996, \bibinfo{title}{{The FU Orionis
  Phenomenon},} \araa, 34, 207, \dodoi{10.1146/annurev.astro.34.1.207}

\bibitem[{T.~J. {Haworth} {et~al.}(2021){Haworth}, {Kim}, {Winter}, {Hines},
  {Clarke}, {Sellek}, {Ballabio}, \& {Stapelfeldt}}]{Haworth2021}
{Haworth}, T.~J., {Kim}, J.~S., {Winter}, A.~J., {et~al.} 2021,
  \bibinfo{title}{{Proplyds in the flame nebula NGC 2024},} \mnras, 501, 3502,
  \dodoi{10.1093/mnras/staa3918}

\bibitem[{T.~J. {Haworth} {et~al.}(2023){Haworth}, {Reiter}, {O'Dell},
  {Zeidler}, {Berne}, {Manara}, {Ballabio}, {Kim}, {et~al.}}]{Haworth2023}
{Haworth}, T.~J., {Reiter}, M., {O'Dell}, C.~R., {et~al.} 2023,
  \bibinfo{title}{{The VLT MUSE NFM view of outflows and externally
  photoevaporating discs near the Orion Bar},} \mnras, 525, 4129,
  \dodoi{10.1093/mnras/stad2581}

\bibitem[{L.~A. {Hillenbrand} {et~al.}(1998){Hillenbrand}, {Strom}, {Calvet},
  {Merrill}, {Gatley}, {Makidon}, {Meyer}, \& {Skrutskie}}]{Hillenbrand1998}
{Hillenbrand}, L.~A., {Strom}, S.~E., {Calvet}, N., {et~al.} 1998,
  \bibinfo{title}{{Circumstellar Disks in the Orion Nebula Cluster},} \aj, 116,
  1816, \dodoi{10.1086/300536}

\bibitem[{D.~J. {Hollenbach} \& A.~G. G.~M. {Tielens}(1997){Hollenbach} \&
  {Tielens}}]{Hollenbach1997}
{Hollenbach}, D.~J., \& {Tielens}, A. G. G.~M. 1997, \bibinfo{title}{{Dense
  Photodissociation Regions (PDRs)},} \araa, 35, 179,
  \dodoi{10.1146/annurev.astro.35.1.179}

\bibitem[{J.~D. {Hunter}(2007){Hunter}}]{Hunter2007}
{Hunter}, J.~D. 2007, \bibinfo{title}{{Matplotlib: A 2D Graphics Environment},}
  Computing in Science and Engineering, 9, 90, \dodoi{10.1109/mcse.2007.55}

\bibitem[{D. {Johnstone} {et~al.}(1998){Johnstone}, {Hollenbach}, \&
  {Bally}}]{Johnstone1998}
{Johnstone}, D., {Hollenbach}, D., \& {Bally}, J. 1998,
  \bibinfo{title}{{Photoevaporation of Disks and Clumps by Nearby Massive
  Stars: Application to Disk Destruction in the Orion Nebula},} \apj, 499, 758,
  \dodoi{10.1086/305658}

\bibitem[{J.~S. {Kim} {et~al.}(2016){Kim}, {Clarke}, {Fang}, \&
  {Facchini}}]{Kim2016}
{Kim}, J.~S., {Clarke}, C.~J., {Fang}, M., \& {Facchini}, S. 2016,
  \bibinfo{title}{{Proplyds around a B1 Star: 42 Orionis in NGC 1977},} \apjl,
  826, L15, \dodoi{10.3847/2041-8205/826/1/l15}

\bibitem[{A. {Kirwan} {et~al.}(2023){Kirwan}, {Manara}, {Whelan}, {Robberto},
  {McLeod}, {Facchini}, {Beccari}, {Miotello}, {et~al.}}]{Kirwan2023}
{Kirwan}, A., {Manara}, C.~F., {Whelan}, E.~T., {et~al.} 2023,
  \bibinfo{title}{{A spectacular jet from the bright 244--440 Orion proplyd:
  The MUSE NFM view},} \aap, 673, A166, \dodoi{10.1051/0004-6361/202245428}

\bibitem[{M. {Kounkel} {et~al.}(2017){Kounkel}, {Hartmann}, {Loinard},
  {Ortiz-Le{\'o}n}, {Mioduszewski}, {Rodr{\'\i}guez}, {Dzib}, {Torres},
  {et~al.}}]{Kounkel2017}
{Kounkel}, M., {Hartmann}, L., {Loinard}, L., {et~al.} 2017,
  \bibinfo{title}{{The Gould's Belt Distances Survey (GOBELINS). II. Distances
  and Structure toward the Orion Molecular Clouds},} \apj, 834, 142,
  \dodoi{10.3847/1538-4357/834/2/142}

\bibitem[{M.~A. {Kuhn} {et~al.}(2021){Kuhn}, {de Souza}, {Krone-Martins},
  {Castro-Ginard}, {Ishida}, {Povich}, {Hillenbrand}, \& {for the COIN
  Collaboration}}]{Kuhn2021}
{Kuhn}, M.~A., {de Souza}, R.~S., {Krone-Martins}, A., {et~al.} 2021,
  \bibinfo{title}{{SPICY: The Spitzer/IRAC Candidate YSO Catalog for the Inner
  Galactic Midplane},} \apjs, 254, 33, \dodoi{10.3847/1538-4365/abe465}

\bibitem[{J.-K. {Lee} \& M.~G. {Burton}(2000){Lee} \& {Burton}}]{Lee2000}
{Lee}, J.-K., \& {Burton}, M.~G. 2000, \bibinfo{title}{{An infrared proper
  motion study of the Orion bullets},} \mnras, 315, 11,
  \dodoi{10.1046/j.1365-8711.2000.03345.x}

\bibitem[{M.~A. {Limbach} {et~al.}(2023){Limbach}, {Soares-Furtado},
  {Vanderburg}, {Best}, {Cody}, {D'Onghia}, {Heller}, {Hensley},
  {et~al.}}]{Limbach2023}
{Limbach}, M.~A., {Soares-Furtado}, M., {Vanderburg}, A., {et~al.} 2023,
  \bibinfo{title}{{The TEMPO Survey. I. Predicting Yields of Transiting
  Exosatellites, Moons, and Planets from a 30 days Survey of Orion with the
  Roman Space Telescope},} \pasp, 135, 014401, \dodoi{10.1088/1538-3873/acafa4}

\bibitem[{L. {Lindegren} {et~al.}(2021){Lindegren}, {Klioner}, {Hern{\'a}ndez},
  {Bombrun}, {Ramos-Lerate}, {Steidelm{\"u}ller}, {Bastian}, {Biermann},
  {et~al.}}]{Lindegren2021}
{Lindegren}, L., {Klioner}, S.~A., {Hern{\'a}ndez}, J., {et~al.} 2021,
  \bibinfo{title}{{Gaia Early Data Release 3. The astrometric solution},} \aap,
  649, A2, \dodoi{10.1051/0004-6361/202039709}

\bibitem[{P.~W. {Lucas} {et~al.}(2024){Lucas}, {Smith}, {Guo}, {Contreras
  Pe{\~n}a}, {Minniti}, {Miller}, {Alonso-Garc{\'\i}a}, {Catelan},
  {et~al.}}]{Lucas2024}
{Lucas}, P.~W., {Smith}, L.~C., {Guo}, Z., {et~al.} 2024, \bibinfo{title}{{The
  most variable VVV sources: eruptive protostars, dipping giants in the nuclear
  disc and others},} \mnras, 528, 1789, \dodoi{10.1093/mnras/stad3929}

\bibitem[{K.~L. {Luhman}(2024){Luhman}}]{Luhman2024}
{Luhman}, K.~L. 2024, \bibinfo{title}{{Candidates for Substellar Members of the
  Orion Nebula Cluster from JWST/NIRCam},} \aj, 168, 230,
  \dodoi{10.3847/1538-3881/ad812a}

\bibitem[{K.~L. {Luhman} {et~al.}(2017){Luhman}, {Robberto}, {Tan}, {Andersen},
  {Gabellini}, {Manara}, {Platais}, \& {Ubeda}}]{Luhman2017}
{Luhman}, K.~L., {Robberto}, M., {Tan}, J.~C., {et~al.} 2017,
  \bibinfo{title}{{New Evidence for the Dynamical Decay of a Multiple System in
  the Orion Kleinmann--Low Nebula*},} \apjl, 838, L3,
  \dodoi{10.3847/2041-8213/aa5ff6}

\bibitem[{A. {Mainzer} {et~al.}(2014){Mainzer}, {Bauer}, {Cutri}, {Grav},
  {Masiero}, {Beck}, {Clarkson}, {Conrow}, {et~al.}}]{Mainzer2014}
{Mainzer}, A., {Bauer}, J., {Cutri}, R.~M., {et~al.} 2014,
  \bibinfo{title}{{Initial Performance of the NEOWISE Reactivation Mission},}
  \apj, 792, 30, \dodoi{10.1088/0004-637x/792/1/30}

\bibitem[{R.~K. {Mann} {et~al.}(2014){Mann}, {Di Francesco}, {Johnstone},
  {Andrews}, {Williams}, {Bally}, {Ricci}, {Hughes}, {et~al.}}]{Mann2014}
{Mann}, R.~K., {Di Francesco}, J., {Johnstone}, D., {et~al.} 2014,
  \bibinfo{title}{{ALMA Observations of the Orion Proplyds},} \apj, 784, 82,
  \dodoi{10.1088/0004-637x/784/1/82}

\bibitem[{E.~L. {Mart{\'\i}n} {et~al.}(2025){Mart{\'\i}n}, {{\v{Z}}erjal},
  {Bouy}, {Martin-Gonzalez}, {Mu{\~n}oz Torres}, {Barrado}, {Olivares},
  {P{\'e}rez-Garrido}, {et~al.}}]{Martin2025}
{Mart{\'\i}n}, E.~L., {{\v{Z}}erjal}, M., {Bouy}, H., {et~al.} 2025,
  \bibinfo{title}{{Euclid: Early Release Observations -- A glance at
  free-floating newborn planets in the $\sigma$ Orionis cluster},} \aap, 697,
  A7, \dodoi{10.1051/0004-6361/202450793}

\bibitem[{M.~J. {McCaughrean} \& C.~R. {O'Dell}(1996){McCaughrean} \&
  {O'Dell}}]{McCaughrean1996}
{McCaughrean}, M.~J., \& {O'Dell}, C.~R. 1996, \bibinfo{title}{{Direct Imaging
  of Circumstellar Disks in the Orion Nebula},} \aj, 111, 1977,
  \dodoi{10.1086/117934}

\bibitem[{M.~J. {McCaughrean} \& S.~G. {Pearson}(2023){McCaughrean} \&
  {Pearson}}]{McCaughrean2023}
{McCaughrean}, M.~J., \& {Pearson}, S.~G. 2023, \bibinfo{title}{{A JWST survey
  of the Trapezium Cluster \& inner Orion Nebula. I. Observations \&
  overview},} arXiv e-prints, arXiv:2310.03552,
  \dodoi{10.48550/arXiv.2310.03552}

\bibitem[{M.~J. {McCaughrean} {et~al.}(1998){McCaughrean}, {Chen}, {Bally},
  {Erickson}, {Thompson}, {Rieke}, {Schneider}, {Stolovy},
  {et~al.}}]{McCaughrean1998}
{McCaughrean}, M.~J., {Chen}, H., {Bally}, J., {et~al.} 1998,
  \bibinfo{title}{{High-Resolution Near-Infrared Imaging of the Orion 114-426
  Silhouette Disk},} \apjl, 492, L157, \dodoi{10.1086/311110}

\bibitem[{S.~T. {Megeath} {et~al.}(2012){Megeath}, {Gutermuth}, {Muzerolle},
  {Kryukova}, {Flaherty}, {Hora}, {Allen}, {Hartmann}, {et~al.}}]{Megeath2012}
{Megeath}, S.~T., {Gutermuth}, R., {Muzerolle}, J., {et~al.} 2012,
  \bibinfo{title}{{The Spitzer Space Telescope Survey of the Orion A and B
  Molecular Clouds. I. A Census of Dusty Young Stellar Objects and a Study of
  Their Mid-infrared Variability},} \aj, 144, 192,
  \dodoi{10.1088/0004-6256/144/6/192}

\bibitem[{S. {Meingast} {et~al.}(2016){Meingast}, {Alves}, {Mardones},
  {Teixeira}, {Lombardi}, {Gro{\ss}schedl}, {Ascenso}, {Bouy},
  {et~al.}}]{Meingast2016}
{Meingast}, S., {Alves}, J., {Mardones}, D., {et~al.} 2016,
  \bibinfo{title}{{VISION - Vienna survey in Orion. I. VISTA Orion A Survey},}
  \aap, 587, A153, \dodoi{10.1051/0004-6361/201527160}

\bibitem[{A. {Mesa-Delgado} {et~al.}(2016){Mesa-Delgado}, {Zapata}, {Henney},
  {Puzia}, \& {Tsamis}}]{MesaDelgado2016}
{Mesa-Delgado}, A., {Zapata}, L., {Henney}, W.~J., {Puzia}, T.~H., \& {Tsamis},
  Y.~G. 2016, \bibinfo{title}{{Protoplanetary Disks in the Hostile Environment
  of Carina},} \apjl, 825, L16, \dodoi{10.3847/2041-8205/825/1/l16}

\bibitem[{A. {Miotello} {et~al.}(2012){Miotello}, {Robberto}, {Potenza}, \&
  {Ricci}}]{Miotello2012}
{Miotello}, A., {Robberto}, M., {Potenza}, M. A.~C., \& {Ricci}, L. 2012,
  \bibinfo{title}{{Evidence of Photoevaporation and Spatial Variation of Grain
  Sizes in the Orion 114-426 Protoplanetary Disk},} \apj, 757, 78,
  \dodoi{10.1088/0004-637x/757/1/78}

\bibitem[{G. {Mosby} {et~al.}(2020){Mosby}, {Rauscher}, {Bennett}, {Cheng},
  {Cheung}, {Cillis}, {Content}, {Cottingham}, {et~al.}}]{Mosby2020}
{Mosby}, G., {Rauscher}, B., {Bennett}, C., {et~al.} 2020,
  \bibinfo{title}{{Properties and characteristics of the Nancy Grace Roman
  Space Telescope H4RG-10 detectors},} Journal of Astronomical Telescopes,
  Instruments, and Systems, 6, 046001, \dodoi{10.1117/1.jatis.6.4.046001}

\bibitem[{R.~S. {Narayan} {et~al.}(2026){Narayan}, {Soares-Furtado}, {Limbach},
  {Ramanujam}, {Vanderburg}, \& {Vos}}]{Narayan2026}
{Narayan}, R.~S., {Soares-Furtado}, M., {Limbach}, M.~A., {et~al.} 2026,
  \bibinfo{title}{{Twinkle Twinkle Little Star, Roman Sees Where You Are:
  Predicting Exoplanet Transit Yields in the Rosette Nebula with the Nancy
  Grace Roman Space Telescope},} \aj, 171, 282,
  \dodoi{10.3847/1538-3881/ae547d}

\bibitem[{C.~R. {O'Dell} \& T. {Doi}(2003){O'Dell} \& {Doi}}]{ODell2003}
{O'Dell}, C.~R., \& {Doi}, T. 2003, \bibinfo{title}{{High Proper Motion
  Features in the Central Orion Nebula},} \aj, 125, 277, \dodoi{10.1086/345512}

\bibitem[{C.~R. {O'Dell} {et~al.}(2015){O'Dell}, {Ferland}, {Henney},
  {Peimbert}, {Garc{\'\i}a-D{\'\i}az}, \& {Rubin}}]{ODell2015}
{O'Dell}, C.~R., {Ferland}, G.~J., {Henney}, W.~J., {et~al.} 2015,
  \bibinfo{title}{{The Nature and Frequency of Outflows from Stars in the
  Central Orion Nebula Cluster},} \aj, 150, 108,
  \dodoi{10.1088/0004-6256/150/4/108}

\bibitem[{C.~R. {O'Dell} \& Z. {Wen}(1994){O'Dell} \& {Wen}}]{ODell1994}
{O'Dell}, C.~R., \& {Wen}, Z. 1994, \bibinfo{title}{{Postrefurbishment mission
  Hubble Space Telescope images of the core of the Orion Nebula: Proplyds,
  Herbig-Haro objects, and measurements of a circumstellar disk},} \apj, 436,
  194, \dodoi{10.1086/174892}

\bibitem[{C.~R. {O'Dell} {et~al.}(1993){O'Dell}, {Wen}, \& {Hu}}]{ODell1993}
{O'Dell}, C.~R., {Wen}, Z., \& {Hu}, X. 1993, \bibinfo{title}{{Discovery of new
  objects in the Orion nebula on HST images - Shocks, compact sources, and
  protoplanetary disks},} \apj, 410, 696, \dodoi{10.1086/172786}

\bibitem[{H. {Ohlendorf} {et~al.}(2013){Ohlendorf}, {Preibisch}, {Gaczkowski},
  {Ratzka}, {Ngoumou}, {Roccatagliata}, \& {Grellmann}}]{Ohlendorf2013}
{Ohlendorf}, H., {Preibisch}, T., {Gaczkowski}, B., {et~al.} 2013,
  \bibinfo{title}{{Discovering young stars in the Gum 31 region with infrared
  observations},} \aap, 552, A14, \dodoi{10.1051/0004-6361/201220218}

\bibitem[{R. {Paladini} {et~al.}(2023){Paladini}, {Zucker}, {Benjamin},
  {Nataf}, {Minniti}, {Zasowski}, {Peek}, {Carey}, {et~al.}}]{Paladini2023}
{Paladini}, R., {Zucker}, C., {Benjamin}, R., {et~al.} 2023,
  \bibinfo{title}{{Roman Early-Definition Astrophysics Survey Opportunity:
  Galactic Roman Infrared Plane Survey (GRIPS)},} arXiv e-prints,
  arXiv:2307.07642, \dodoi{10.48550/arXiv.2307.07642}

\bibitem[{K.~M. {Pontoppidan} {et~al.}(2022){Pontoppidan}, {Barrientes},
  {Blome}, {Braun}, {Brown}, {Carruthers}, {Coe}, {DePasquale},
  {et~al.}}]{Pontoppidan2022}
{Pontoppidan}, K.~M., {Barrientes}, J., {Blome}, C., {et~al.} 2022,
  \bibinfo{title}{{The JWST Early Release Observations},} \apjl, 936, L14,
  \dodoi{10.3847/2041-8213/ac8a4e}

\bibitem[{T.~P. {Ray} {et~al.}(2023){Ray}, {McCaughrean}, {Caratti o Garatti},
  {Kavanagh}, {Justtanont}, {van Dishoeck}, {Reitsma}, {Beuther},
  {et~al.}}]{Ray2023}
{Ray}, T.~P., {McCaughrean}, M.~J., {Caratti o Garatti}, A., {et~al.} 2023,
  \bibinfo{title}{{Outflows from the youngest stars are mostly molecular},}
  \nat, 622, 48, \dodoi{10.1038/s41586-023-06551-1}

\bibitem[{L.~M. {Rebull} {et~al.}(2015){Rebull}, {Stauffer}, {Cody},
  {G{\"u}nther}, {Hillenbrand}, {Poppenhaeger}, {Wolk}, {Hora}, {Hernandez},
  {Bayo}, {et~al.}}]{Rebull2015}
{Rebull}, L.~M., {Stauffer}, J.~R., {Cody}, A.~M., {et~al.} 2015,
  \bibinfo{title}{{YSOVAR: Mid-infrared Variability in NGC 1333},} \aj, 150,
  175, \dodoi{10.1088/0004-6256/150/6/175}

\bibitem[{T.~A. {Rector} {et~al.}(2025){Rector}, {Prato}, {Kerr}, {Papraniku},
  \& {Fisk}}]{Rector2025}
{Rector}, T.~A., {Prato}, L., {Kerr}, R., {Papraniku}, E., \& {Fisk}, K. 2025,
  \bibinfo{title}{{The Herbig-Haro Outflow Content and Star-forming Environment
  of Circinus West and East},} \aj, 169, 313, \dodoi{10.3847/1538-3881/adc2f3}

\bibitem[{B. {Reipurth} \& C. {Aspin}(2004){Reipurth} \&
  {Aspin}}]{ReipurthAspin2004}
{Reipurth}, B., \& {Aspin}, C. 2004, \bibinfo{title}{{IRAS 05436-0007 and the
  Emergence of M c Neil's Nebula},} \apjl, 606, L119, \dodoi{10.1086/421393}

\bibitem[{B. {Reipurth} \& J. {Bally}(2001){Reipurth} \&
  {Bally}}]{Reipurth2001}
{Reipurth}, B., \& {Bally}, J. 2001, \bibinfo{title}{{Herbig-Haro Flows: Probes
  of Early Stellar Evolution},} \araa, 39, 403,
  \dodoi{10.1146/annurev.astro.39.1.403}

\bibitem[{B. {Reipurth} {et~al.}(1998){Reipurth}, {Bally}, {Fesen}, \&
  {Devine}}]{Reipurth1998}
{Reipurth}, B., {Bally}, J., {Fesen}, R.~A., \& {Devine}, D. 1998,
  \bibinfo{title}{{Protostellar jets irradiated by massive stars},} \nat, 396,
  343, \dodoi{10.1038/24562}

\bibitem[{M. {Reiter} {et~al.}(2017){Reiter}, {Kiminki}, {Smith}, \&
  {Bally}}]{Reiter2017}
{Reiter}, M., {Kiminki}, M.~M., {Smith}, N., \& {Bally}, J. 2017,
  \bibinfo{title}{{Proper motions of collimated jets from intermediate-mass
  protostars in the Carina Nebula},} \mnras, 470, 4671,
  \dodoi{10.1093/mnras/stx1489}

\bibitem[{M. {Reiter} {et~al.}(2022){Reiter}, {Morse}, {Smith}, {Haworth},
  {Kuhn}, \& {Klaassen}}]{Reiter2022}
{Reiter}, M., {Morse}, J.~A., {Smith}, N., {et~al.} 2022, \bibinfo{title}{{Deep
  diving off the `Cosmic Cliffs': previously hidden outflows in NGC 3324
  revealed by JWST},} \mnras, 517, 5382, \dodoi{10.1093/mnras/stac2820}

\bibitem[{M. {Reiter} \& N. {Smith}(2013){Reiter} \& {Smith}}]{Reiter2013}
{Reiter}, M., \& {Smith}, N. 2013, \bibinfo{title}{{HST/WFC3 imaging of
  protostellar jets in Carina: [Fe II] emission tracing massive jets from
  intermediate-mass protostars},} \mnras, 433, 2226,
  \dodoi{10.1093/mnras/stt889}

\bibitem[{L. {Ricci} {et~al.}(2008){Ricci}, {Robberto}, \&
  {Soderblom}}]{Ricci2008}
{Ricci}, L., {Robberto}, M., \& {Soderblom}, D.~R. 2008, \bibinfo{title}{{The
  Hubble Space Telescope/Advanced Camera for Surveys Atlas of Protoplanetary
  Disks in the Great Orion Nebula},} \aj, 136, 2136,
  \dodoi{10.1088/0004-6256/136/5/2136}

\bibitem[{M.~J. {Rieke} {et~al.}(2023){Rieke}, {Kelly}, {Misselt},
  {Stansberry}, {Boyer}, {Beatty}, {Egami}, {Florian}, {et~al.}}]{Rieke2023}
{Rieke}, M.~J., {Kelly}, D.~M., {Misselt}, K., {et~al.} 2023,
  \bibinfo{title}{{Performance of NIRCam on JWST in Flight},} \pasp, 135,
  028001, \dodoi{10.1088/1538-3873/acac53}

\bibitem[{M. {Robberto} {et~al.}(2010){Robberto}, {Soderblom}, {Scandariato},
  {Smith}, {Da Rio}, {Pagano}, \& {Spezzi}}]{Robberto2010}
{Robberto}, M., {Soderblom}, D.~R., {Scandariato}, G., {et~al.} 2010,
  \bibinfo{title}{{A Wide-field Survey of the Orion Nebula Cluster in the
  Near-infrared},} \aj, 139, 950, \dodoi{10.1088/0004-6256/139/3/950}

\bibitem[{M. {Robberto} {et~al.}(2013){Robberto}, {Soderblom}, {Bergeron},
  {Kozhurina-Platais}, {Makidon}, {McCullough}, {McMaster}, {Panagia},
  {et~al.}}]{Robberto2013}
{Robberto}, M., {Soderblom}, D.~R., {Bergeron}, E., {et~al.} 2013,
  \bibinfo{title}{{The Hubble Space Telescope Treasury Program on the Orion
  Nebula Cluster},} \apjs, 207, 10, \dodoi{10.1088/0067-0049/207/1/10}

\bibitem[{C. {Rodrigo} {et~al.}(2012){Rodrigo}, {Solano}, \&
  {Bayo}}]{Rodrigo2012}
{Rodrigo}, C., {Solano}, E., \& {Bayo}, A. 2012, {SVO Filter Profile Service
  Version 1.0}, IVOA Working Draft 15 October 2012
  \dodoi{10.5479/ADS/bib/2012ivoa.rept.1015R}

\bibitem[{C. {Rodrigo} {et~al.}(2024){Rodrigo}, {Cruz}, {Aguilar}, {Aller},
  {Solano}, {G{\'a}lvez-Ortiz}, {Jim{\'e}nez-Esteban}, {Mas-Buitrago}, {Bayo},
  {Cort{\'e}s-Contreras}, {et~al.}}]{Rodrigo2024}
{Rodrigo}, C., {Cruz}, P., {Aguilar}, J.~F., {et~al.} 2024,
  \bibinfo{title}{{Photometric segregation of dwarf and giant FGK stars using
  the SVO Filter Profile Service and photometric tools},} \aap, 689, A93,
  \dodoi{10.1051/0004-6361/202449998}

\bibitem[{L.~F. {Rodr{\'\i}guez} {et~al.}(2017){Rodr{\'\i}guez}, {Dzib},
  {Loinard}, {Zapata}, {G{\'o}mez}, {Menten}, \& {Lizano}}]{Rodriguez2017}
{Rodr{\'\i}guez}, L.~F., {Dzib}, S.~A., {Loinard}, L., {et~al.} 2017,
  \bibinfo{title}{{The Proper Motions of the Double Radio Source n in the Orion
  BN/KL Region},} \apj, 834, 140, \dodoi{10.3847/1538-4357/834/2/140}

\bibitem[{{Roman Galactic Plane Survey Definition Committee}(2025)}]{RGPS2025}
{Roman Galactic Plane Survey Definition Committee}. 2025,
  \bibinfo{title}{{Roman Galactic Plane Survey Definition Committee Report},}
  arXiv e-prints, arXiv:2511.07494, \dodoi{10.48550/arXiv.2511.07494}

\bibitem[{{Roman Observations Time Allocation Committee} \& {Core Community
  Survey Definition Committees}(2025)}]{ROTAC2025}
{Roman Observations Time Allocation Committee}, \& {Core Community Survey
  Definition Committees}. 2025, \bibinfo{title}{{Roman Observations Time
  Allocation Committee: Final Report and Recommendations},} arXiv e-prints,
  arXiv:2505.10574, \dodoi{10.48550/arXiv.2505.10574}

\bibitem[{E.~J. {Safron} {et~al.}(2015){Safron}, {Fischer}, {Megeath},
  {Furlan}, {Stutz}, {Stanke}, {Billot}, {Rebull}, {et~al.}}]{Safron2015}
{Safron}, E.~J., {Fischer}, W.~J., {Megeath}, S.~T., {et~al.} 2015,
  \bibinfo{title}{{HOPS 383: An Outbursting Class 0 Protostar in Orion},}
  \apjl, 800, L5, \dodoi{10.1088/2041-8205/800/1/l5}

\bibitem[{M.~F. {Skrutskie} {et~al.}(2006){Skrutskie}, {Cutri}, {Stiening},
  {Weinberg}, {Schneider}, {Carpenter}, {Beichman}, {Capps},
  {et~al.}}]{Skrutskie2006}
{Skrutskie}, M.~F., {Cutri}, R.~M., {Stiening}, R., {et~al.} 2006,
  \bibinfo{title}{{The Two Micron All Sky Survey (2MASS)},} \aj, 131, 1163,
  \dodoi{10.1086/498708}

\bibitem[{N. {Smith} {et~al.}(2003){Smith}, {Bally}, \& {Morse}}]{Smith2003}
{Smith}, N., {Bally}, J., \& {Morse}, J.~A. 2003, \bibinfo{title}{{Numerous
  Proplyd Candidates in the Harsh Environment of the Carina Nebula},} \apjl,
  587, L105, \dodoi{10.1086/375312}

\bibitem[{N. {Smith} {et~al.}(2010){Smith}, {Bally}, \& {Walborn}}]{Smith2010}
{Smith}, N., {Bally}, J., \& {Walborn}, N.~R. 2010, \bibinfo{title}{{HST/ACS
  H$\alpha$ imaging of the Carina Nebula: outflow activity traced by irradiated
  Herbig-Haro Jets},} \mnras, 405, 1153,
  \dodoi{10.1111/j.1365-2966.2010.16520.x}

\bibitem[{M. {Soares-Furtado} {et~al.}(2024){Soares-Furtado}, {Limbach},
  {Vanderburg}, {Bally}, {Becker}, {Rosen}, {Bouma}, {Vos},
  {et~al.}}]{SoaresFurtado2024}
{Soares-Furtado}, M., {Limbach}, M.~A., {Vanderburg}, A., {et~al.} 2024,
  \bibinfo{title}{{The TEMPO Survey II: Science Cases Leveraged from a Proposed
  30-Day Time Domain Survey of the Orion Nebula with the Nancy Grace Roman
  Space Telescope},} arXiv e-prints, arXiv:2406.01492,
  \dodoi{10.48550/arXiv.2406.01492}

\bibitem[{D. {Spergel} {et~al.}(2015){Spergel}, {Gehrels}, {Baltay}, {Bennett},
  {Breckinridge}, {Donahue}, {Dressler}, {Gaudi}, {et~al.}}]{Spergel2015}
{Spergel}, D., {Gehrels}, N., {Baltay}, C., {et~al.} 2015,
  \bibinfo{title}{{Wide-Field InfrarRed Survey Telescope-Astrophysics Focused
  Telescope Assets WFIRST-AFTA 2015 Report},} arXiv e-prints, arXiv:1503.03757,
  \dodoi{10.48550/arXiv.1503.03757}

\bibitem[{T. {Stanke} {et~al.}(2002){Stanke}, {McCaughrean}, \&
  {Zinnecker}}]{Stanke2002}
{Stanke}, T., {McCaughrean}, M.~J., \& {Zinnecker}, H. 2002,
  \bibinfo{title}{{An unbiased H$_2$ survey for protostellar jets in Orion A.
  II. The infrared survey data},} \aap, 392, 239,
  \dodoi{10.1051/0004-6361:20020763}

\bibitem[{B. {Stecklum} {et~al.}(1998){Stecklum}, {Henning}, {Feldt},
  {Hayward}, {Hoare}, {Hofner}, \& {Richter}}]{Stecklum1998}
{Stecklum}, B., {Henning}, T., {Feldt}, M., {et~al.} 1998, \bibinfo{title}{{The
  Ultracompact H {\sc ii} Region G5.97-1.17: An Evaporating Circumstellar Disk
  in M8},} \aj, 115, 767, \dodoi{10.1086/300204}

\bibitem[{S. {Takahashi} {et~al.}(2008){Takahashi}, {Saito}, {Ohashi},
  {Kusakabe}, {Takakuwa}, {Shimajiri}, {Tamura}, \& {Kawabe}}]{Takahashi2008}
{Takahashi}, S., {Saito}, M., {Ohashi}, N., {et~al.} 2008,
  \bibinfo{title}{{Millimeter- and Submillimeter-Wave Observations of the
  OMC-2/3 Region. III. An Extensive Survey for Molecular Outflows},} \apj, 688,
  344, \dodoi{10.1086/592212}

\bibitem[{K.~N.~R. {Taylor} {et~al.}(1984){Taylor}, {Storey}, {Sandell},
  {Williams}, \& {Zealey}}]{Taylor1984}
{Taylor}, K. N.~R., {Storey}, J. W.~V., {Sandell}, G., {Williams}, P.~M., \&
  {Zealey}, W.~J. 1984, \bibinfo{title}{{Molecular hydrogen jets from the Orion
  nebula},} \nat, 311, 236, \dodoi{10.1038/311236a0}

\bibitem[{{The Astropy Collaboration} {et~al.}(2022){The Astropy
  Collaboration}, {Price-Whelan}, {Lim}, {Earl}, {Starkman}, {Bradley},
  {Shupe}, {Patil}, {et~al.}}]{Astropy2022}
{The Astropy Collaboration}, {Price-Whelan}, A.~M., {Lim}, P.~L., {et~al.}
  2022, \bibinfo{title}{{The Astropy Project: Sustaining and Growing a
  Community-oriented Open-source Project and the Latest Major Release (v5.0) of
  the Core Package*},} \apj, 935, 167, \dodoi{10.3847/1538-4357/ac7c74}

\bibitem[{H.~B. {Throop} {et~al.}(2001){Throop}, {Bally}, {Esposito}, \&
  {McCaughrean}}]{Throop2001}
{Throop}, H.~B., {Bally}, J., {Esposito}, L.~W., \& {McCaughrean}, M.~J. 2001,
  \bibinfo{title}{{Evidence for Dust Grain Growth in Young Circumstellar
  Disks},} Science, 292, 1686, \dodoi{10.1126/science.1059093}

\bibitem[{J.~J. {Tobin} {et~al.}(2026){Tobin}, {Johnstone}, {Herczeg}, {Lee},
  {Lee}, {Contreras Pe{\~n}a}, {Yoon}, \& {Mairs}}]{Tobin2026}
{Tobin}, J.~J., {Johnstone}, D., {Herczeg}, G., {et~al.} 2026,
  \bibinfo{title}{{Radio Continuum and Water Maser Monitoring of the Outburst
  in HOPS 373: Free-Free Emission Does Not Respond to the Outburst},} \aj, 172,
  6, \dodoi{10.3847/1538-3881/ae6502}

\bibitem[{J.~T. {Trauger} {et~al.}(1994){Trauger}, {Ballester}, {Burrows},
  {Casertano}, {Clarke}, {Crisp}, {Evans}, {Gallagher}, {Griffiths}, {Hester},
  {Hoessel}, {Holtzman}, {Krist}, {Mould}, {Scowen}, {Stapelfeldt}, {Watson},
  \& {Westphal}}]{Trauger1994}
{Trauger}, J.~T., {Ballester}, G.~E., {Burrows}, C.~J., {et~al.} 1994,
  \bibinfo{title}{{The on-orbit performance of WFPC2},} \apjl, 435, L3,
  \dodoi{10.1086/187580}

\bibitem[{S. {van der Walt} {et~al.}(2014){van der Walt}, {Sch{\"o}nberger},
  {Nunez-Iglesias}, {Boulogne}, {Warner}, {Yager}, {Gouillart}, \&
  {Yu}}]{vanderWalt2014}
{van der Walt}, S., {Sch{\"o}nberger}, J.~L., {Nunez-Iglesias}, J., {et~al.}
  2014, \bibinfo{title}{{scikit-image: image processing in Python},} PeerJ, 2,
  e453, \dodoi{10.7717/peerj.453}

\bibitem[{P. {Virtanen} {et~al.}(2020){Virtanen}, {Gommers}, {Oliphant},
  {Haberland}, {Reddy}, {Cournapeau}, {Burovski}, {Peterson},
  {et~al.}}]{Virtanen2020}
{Virtanen}, P., {Gommers}, R., {Oliphant}, T.~E., {et~al.} 2020,
  \bibinfo{title}{{SciPy 1.0: fundamental algorithms for scientific computing
  in Python},} Nature Methods, 17, 261, \dodoi{10.1038/s41592-019-0686-2}

\bibitem[{A.~J. {Winter} {et~al.}(2018){Winter}, {Clarke}, {Rosotti}, {Ih},
  {Facchini}, \& {Haworth}}]{Winter2018}
{Winter}, A.~J., {Clarke}, C.~J., {Rosotti}, G., {et~al.} 2018,
  \bibinfo{title}{{Protoplanetary disc truncation mechanisms in stellar
  clusters: comparing external photoevaporation and tidal encounters},} \mnras,
  478, 2700, \dodoi{10.1093/mnras/sty984}

\bibitem[{A.~J. {Winter} \& T.~J. {Haworth}(2022){Winter} \&
  {Haworth}}]{Winter2022}
{Winter}, A.~J., \& {Haworth}, T.~J. 2022, \bibinfo{title}{{The external
  photoevaporation of planet-forming discs},} European Physical Journal Plus,
  137, 1132, \dodoi{10.1140/epjp/s13360-022-03314-1}

\bibitem[{L. {Wolniewicz} {et~al.}(1998){Wolniewicz}, {Simbotin}, \&
  {Dalgarno}}]{Wolniewicz1998}
{Wolniewicz}, L., {Simbotin}, I., \& {Dalgarno}, A. 1998,
  \bibinfo{title}{{Quadrupole Transition Probabilities for the Excited
  Rovibrational States of H$_2$},} \apjs, 115, 293, \dodoi{10.1086/313091}

\bibitem[{E.~L. {Wright} {et~al.}(2010){Wright}, {Eisenhardt}, {Mainzer},
  {Ressler}, {Cutri}, {Jarrett}, {Kirkpatrick}, {Padgett},
  {et~al.}}]{Wright2010}
{Wright}, E.~L., {Eisenhardt}, P. R.~M., {Mainzer}, A.~K., {et~al.} 2010,
  \bibinfo{title}{{The Wide-field Infrared Survey Explorer (WISE): Mission
  Description and Initial On-orbit Performance},} \aj, 140, 1868,
  \dodoi{10.1088/0004-6256/140/6/1868}

\bibitem[{N.~J. {Wright} {et~al.}(2012){Wright}, {Drake}, {Drew}, {Guarcello},
  {Gutermuth}, {Hora}, \& {Kraemer}}]{Wright2012}
{Wright}, N.~J., {Drake}, J.~J., {Drew}, J.~E., {et~al.} 2012,
  \bibinfo{title}{{Photoevaporating Proplyd-like Objects in Cygnus OB2},}
  \apjl, 746, L21, \dodoi{10.1088/2041-8205/746/2/l21}

\bibitem[{A. {Youngblood} {et~al.}(2016){Youngblood}, {Ginsburg}, \&
  {Bally}}]{Youngblood2016}
{Youngblood}, A., {Ginsburg}, A., \& {Bally}, J. 2016, \bibinfo{title}{{The
  Orion Fingers: Near-IR Spectral Imaging of an Explosive Outflow},} \aj, 151,
  173, \dodoi{10.3847/0004-6256/151/6/173}

\bibitem[{K.~C. {Yu} {et~al.}(1997){Yu}, {Bally}, \& {Devine}}]{Yu1997}
{Yu}, K.~C., {Bally}, J., \& {Devine}, D. 1997, \bibinfo{title}{{Shock-excited
  H$_2$ Flows in OMC-2 and OMC-3},} \apjl, 485, L45, \dodoi{10.1086/310799}

\bibitem[{W. {Zakri} {et~al.}(2022){Zakri}, {Megeath}, {Fischer}, {Gutermuth},
  {Furlan}, {Hartmann}, {Karnath}, {Osorio}, {et~al.}}]{Zakri2022}
{Zakri}, W., {Megeath}, S.~T., {Fischer}, W.~J., {et~al.} 2022,
  \bibinfo{title}{{The Rate, Amplitude, and Duration of Outbursts from Class 0
  Protostars in Orion},} \apjl, 924, L23, \dodoi{10.3847/2041-8213/ac46ae}

\bibitem[{L.~A. {Zapata} {et~al.}(2009){Zapata}, {Schmid-Burgk}, {Ho},
  {Rodr{\'\i}guez}, \& {Menten}}]{Zapata2009}
{Zapata}, L.~A., {Schmid-Burgk}, J., {Ho}, P. T.~P., {Rodr{\'\i}guez}, L.~F.,
  \& {Menten}, K.~M. 2009, \bibinfo{title}{{Explosive Disintegration of a
  Massive Young Stellar System in Orion},} \apjl, 704, L45,
  \dodoi{10.1088/0004-637x/704/1/l45}

\end{thebibliography}

\end{document}